# Certified Structural Reliability Theory— Part I: Mathematical Foundation

**Mohsen Rashki**
Department of Architecture Engineering, University of Sistan and Baluchestan, Zahedan, Iran

## Abstract

This study calls for a shift in what a reliability analysis is expected to deliver. Classical reliability methods have generally been organized around a single question: *how can the failure probability be computed as accurately and efficiently as possible?* Over the past decades, many efficient algorithms have been developed in answer to this question. Yet these methods often yield different failure probabilities for the same problem, with no basis for deciding which is correct. We therefore provide the mathematical basis for a fundamental shift — from efficiently estimating a single value to certifying what limited information can guarantee.

Central to this shift is the structural certificate: an explicit bound on the discrepancy between the computational model and the true performance function. This study establishes the mathematical foundations of reliability certification and shows that, from finite evaluations alone, no algorithm—however sophisticated—can guarantee a nontrivial deterministic interval for the true failure probability over an unrestricted class of performance functions. Given a valid structural certificate, the input space is partitioned into certainly safe, certainly failed, and ambiguous regions, yielding a guaranteed interval that contains the true failure probability. When needed, targeted sampling within the ambiguity region refines the numerical reliability interval at the standard Monte Carlo rate. The framework also establishes probabilistic reliability guarantees, extending the analysis beyond rigorous pointwise error bounds to black-box settings in which only input–output data are available. As an illustration, we certify the classical FORM and SORM approximations. Rather than relying on a point estimate whose accuracy rests on unverified assumptions, the framework provides a reliability interval justified by the available evidence and the stated certification assumptions.

## 1. Introduction

The failure probability of a system or component in structural reliability analysis is defined by the integral

$$P_f = P(g(\mathbf{X}) \leq 0) = \int_{\{g(\mathbf{x}) \leq 0\}} p_X(\mathbf{x})\, d\mathbf{x}, \tag{1.1}$$

where $\mathbf{X} \sim P_X$ is a random vector encoding loads, material properties, and environmental conditions, and $g: \mathbb{R}^d \to \mathbb{R}$ is the performance function adopted in the analysis, with $g(\mathbf{x}) \leq 0$ denoting failure [1].

To estimate this integral, Monte Carlo simulation (MCS) – drawing independent samples $\mathbf{X}_1, \ldots, \mathbf{X}_N$ from $p$ and computing the fraction with $g(\mathbf{X}_i) \leq 0$ – is the gold standard because it makes no assumptions about the geometry of the failure domain. However, in most engineering applications, each evaluation of $g$ requires an expensive finite-element or multi-physics simulation, making direct MCS infeasible for the rare-event probabilities of practical interest [2].

Over five decades, the field has responded with a rich ecosystem of methods [3]: analytical methods (e.g., First/Second order reliability methods FORM/SORM [4], [5], [6], [7]), simulation-based techniques (e.g., importance sampling [8], [9], [10], subset simulation [11], [12], line sampling [13], [14], [15], soft Monte Carlo [16], control variates [17] ,[18], [19]), probability density evolution methods [20], [21], and others [22], [23]. These methods, originally developed for structural reliability, have since been adopted across many scientific and engineering disciplines, and have been extended to accommodate a wide range of performance function types; not only smooth functions but also non-differentiable, discontinuous, or black-box responses.

While a vast number of methods have been developed, each is founded on certain assumptions [19], [24]. Consequently, an approach is only capable of efficiently solving problems that align with its assumptions; otherwise, the results can be highly misleading. A fundamental problem is that discerning the underlying structure of the problem at hand and choosing the appropriate method requires considerable skill and experience, making it difficult for many practitioners. Following this, for decades, structural reliability analysis has remained, to a significant degree, subjective [24]. Researcher $a$ obtains a failure probability using method $\mathcal{M}_a$ with $\mathcal{N}_a$ function evaluations; researcher $c$ obtains a different value using method $\mathcal{M}_c$ with $\mathcal{N}_c$ evaluations. In the absence of explicit guarantee, it is generally not possible to prove which of several estimates is closest to the true failure probability, or which method is most reliable for a given problem. Because problems vary in structure and each method rests on its own, often unstated, assumptions, selecting an appropriate method becomes a matter of experience and problem-specific insight.

The past decade has seen a proliferation of surrogate-based [25] and active-learning approaches to reduce the cost of evaluating the expensive performance function $g$ [15], [26], [27], [28]. A natural strategy combines a surrogate with Monte Carlo simulation, bypassing the restrictive assumptions of analytical or simulation-based methods [29], [30]. Yet surrogates are not free of their own assumptions – each embeds implicit prior beliefs about smoothness, stationarity, or functional form. When these assumptions mismatch the true behaviour of $g$, the resulting failure probability estimates can be severely biased and wholly misleading.

Separate from these practical challenges, diverse as these methods are, they share a structural assumption that is very important but rarely stated and justified: the computational model $g$ used in the analysis is taken to be the true performance function $g^*$. In reality, $g$ is a finite-element discretisation, an empirical regression, or a data-driven surrogate – each carrying an irreducible approximation error. This error, often known as model uncertainty, is fundamentally distinct from the aleatory variability of the input variables. Acknowledging that model error is unavoidable [31], some researchers have developed explicit treatments of it [32], [33], [34], [35]. The Bayesian calibration framework [36] for instance, models the discrepancy $\delta(\mathbf{x}) = g^*(\mathbf{x}) - g(\mathbf{x})$ as a Gaussian process, providing a probabilistic description of the bias. In a complementary approach, [31] constructs a conservatism index that quantifies, from model error statistics alone, how much a simplified model over- or under-estimates the true failure probability. For FEM-based reliability analysis, a posteriori discretization error estimators are used to construct classifiers that yield guaranteed bounds on the true probability of failure and eliminate the effect of model uncertainty [37], [38]. Despite these advances, few practitioners incorporate such considerations into their work – indeed, many may not even be aware of the issue. Consequently, model uncertainty remains a problematic, often unexamined assumption behind countless analyses that employ finite-element models, PDE solvers, CFD, or empirical regression without any explicit account of the error in the model itself (see Figure 1).

These observations highlight that reliability analysis, as currently practiced, has evolved in a way that makes it difficult to address three interconnected challenges simultaneously: (i) the severe limitation on the number of function calls, (ii) the choice between a direct reliability method and a surrogate-based approach, and (iii) the proper incorporation of model uncertainty. Compounding this difficulty, the rapid growth of the literature makes it increasingly hard to identify the fundamental issues that risk being obscured.

In line with [39], [40], and the issues raised above — and consistent with the epistemological view that probability statements are conditional on knowledge rather than data alone — we treat the failure probability throughout the following sections as conditional on two inputs: knowledge about the model and the physical system, and information derived from function evaluations performed by the reliability algorithm.

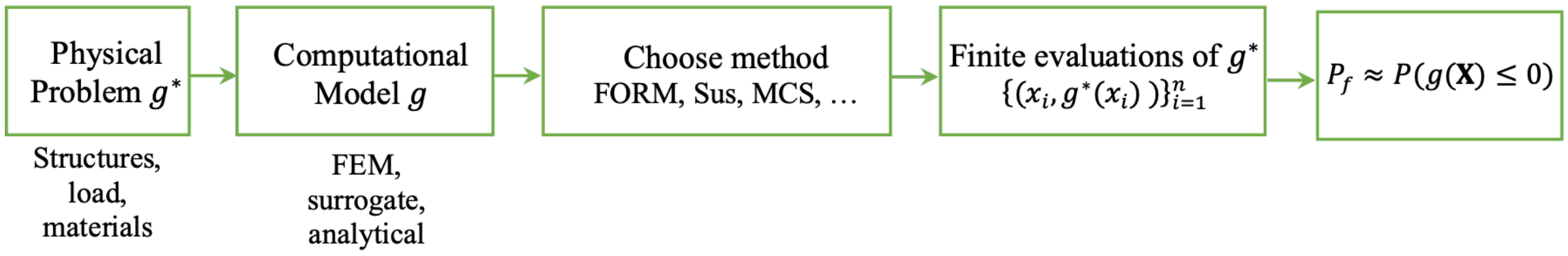

Figure 1. Classical reliability analysis produces a point estimate whose accuracy depends on unverified assumptions, not on the method.

## 1.1 The necessity and consequences of a certificate

Consider the true performance function $g^*$ and the computational model $g$ that a practitioner actually uses in Eq. (1.1) – whether a computational model, finite-element discretisation, an empirical regression, or a data-driven surrogate – to estimate the failure probability. Let $B(\mathbf{x})$ denote a pointwise bound on the error, i.e.

$$| g(\mathbf{x}) - g^*(\mathbf{x}) | \leq B(\mathbf{x}) \quad \forall \mathbf{x},$$

which guarantees that, for every point in the input space, the approximation error is at most $B(\mathbf{x})$.

By ignoring model uncertainty, practitioners implicitly set $B \equiv 0$; they answer not “*what is* $P(g^*(\boldsymbol{X}) \leq 0)$*?*” but “*what is* $P(g(\boldsymbol{X}) \leq 0)$?” These two quantities can differ drastically [41]. To highlight the consequences of ignoring even very small model error, consider a finite-element model of a structure; a mesh that is adequate for predicting the maximum displacement may, when used in a reliability analysis with a narrow failure threshold, produce a failure probability that differs from the converged mesh solution by an order of magnitude (e.g., [42]). No amount of Monte Carlo sampling can correct this because the error is structural, not statistical.

Acknowledging that such an error — that is, $B(\mathbf{x}) > 0$ — is unavoidable in probability estimation leads immediately to a different question from the one the field has traditionally asked. The traditional question is: “*Given the model* $g$*, how do we estimate* $P_f$ *accurately and efficiently?*” This study demonstrates that the meaningful question in the presence of model error is not one of estimation but of certification: “*what values of* $P_f$ *are forced by the evidence, and what is the narrowest provable interval?”* This is not a question about algorithmic efficiency. It is a question about the fundamental limits of what any method – present or future – can certify from a given body of evidence. Answering it is the purpose of this paper.

A first answer is that, without the error bound $B$, finite observations of $g^*$ cannot support any nontrivial deterministic bound on $P_f$. In Section 2, Theorem 2.1 proves that any finite set of evaluations of $g^*$ — the very data used by classical reliability methods — can be exactly interpolated by two continuous functions whose failure probabilities are arbitrarily close to $1$ and $0$, respectively. Therefore, when only data are used for probability estimation, the uncertainty interval is the full range from zero to one, and any computed estimate is unsubstantiated and carries no certificate. Hence, finite data alone are insufficient to determine $P_f$.

This limitation applies equally to any computational model used directly as a performance function (a finite element model or CFD solver, for instance) and to any surrogate model fitted to finite data (a Gaussian process or neural network, for instance). In all cases, the essential input is a pointwise error certificate $B$ that bounds the discrepancy between the model and the true physical response.

A second answer follows once such a certificate is available. The certificate $B$ partitions the input space into three disjoint regions: a certainly-failed region $S^- = \{x: g(x) \leq -B(x)\}$, where $g^*(x) \leq 0$ is guaranteed; a certainly-safe region $S^+ = \{x: g(x) > B(x)\}$, where $g^*(x) > 0$ is guaranteed; and an ambiguity region $A = \{x: -B(x) < g(x) \leq B(x)\}$, where the certificate interval straddles zero and the sign of $g^*$ cannot be determined. The probability of the ambiguity region, $M_A = P(X \in A)$, is the ambiguity mass, and $P_c = P(X \in S^-) = P\left(g(X) \leq -B(X)\right)$ is the probability of the certainly-failed region. Failure probability is therefore confined to $[P_c,\ P_c + M_A]$. Both $P_c$ and $M_A$ are computable from the model and the certificate alone, without additional evaluations of $g^*$.

The attainability result of Section 3 (Theorem 3.1) makes this interval exact for the set of all functions within the certified band: every value in $[P_c, P_c + M_A]$ is the failure probability of some such function that is consistent with the data. Hence, when $M_A > 0$, the failure probabilities consistent with the evidence do not collapse to a single value. The result does not depend on how $g$ was produced. Once a valid certificate $B$ is supplied, the same interval follows whether $g$ comes from Monte Carlo simulation, FORM, SORM, importance sampling, subset simulation, line sampling, a finite-element or CFD analysis, or a surrogate.

The framework applies under two types of structural certificate, which are treated in a deterministic and a probabilistic sense. If the certificate is pointwise — meaning the inequality $|\, g(\boldsymbol{x}) - g^*(\boldsymbol{x}) \,| \leq B(\boldsymbol{x})$ is valid for all $\boldsymbol{x}$ in the entire input space — then the interval $[P_c, P_c + M_A]$ is guaranteed in a deterministic sense: the true failure probability is certainly contained. When only a probabilistic certificate is available — e.g., a scalar $B$ satisfying $\mathbb{P}(|\, g(\boldsymbol{X}) - g^*(\boldsymbol{X}) \,| \leq B) \geq 1 - \alpha$ as provided by split conformal prediction [43], [44], [45]– the expected certified interval $[\mathbb{E}[P_c] - \alpha\,,\ \mathbb{E}[P_c + M_A] + \alpha\,]$ can be established for true $P_f$ [46]. Corresponding high-probability bounds can also be derived.

## 1.2 Position of proposed framework in the literature

Apart from the model uncertainty issue discussed in Section 1.1, the proposed framework sits at the confluence of several research traditions, contributing a distinct new element to each.

Imprecise probability and p-box methods [47], [48], [49] represent uncertainty as a set of distributions, in which that set is typically provided as an input – specified subjectively or derived from interval parameters. The certified interval $[P_c, P_c + M_A]$ we propose in this study is a probability interval in the sense of imprecise probability theory. The lower probability is $P_c$ and the upper probability is $P_c + M_A$; the set of admissible failure probabilities is $\{P_X(h \leq 0): h \in H(g, B)\}$, the image of the class of admissible functions. Here the uncertainty is about the performance function, with the input distribution fixed, whereas p-boxes and credal sets describe uncertainty about the input distribution. The two perspectives are complementary and can be combined. Unlike classical imprecise probability, where the set is often elicited subjectively, the interval is derived from a pointwise error certificate and is exact for the class of functions within the certified band (Theorem 3.1). Its midpoint is the minimax-optimal point summary (Theorem 3.2). Thus, the framework can be seen as a certified, data-driven instance of imprecise probability. Bayesian active learning for reliability [50], [51], [52] provides useful surrogate-uncertainty estimates, but its measures are model-dependent; Theorem 2.1 shows why model-free guarantees demand a certificate as an explicit external input.

Multifidelity and surrogate-correction methods [36], [53], [54] approximate the true model $g^*$ (high-fidelity, HF) by a low-fidelity (LF) surrogate $g_n$, with the goal of minimising the number of expensive HF runs. The overwhelming majority of such methods are heuristic, based on model discrepancy correction or weighted fusions of multiple LF sources, and do not provide a guarantee on the final failure probability. The present paper, by contrast, shows that any pair $(g, B)$ – where $B$ is a pointwise error certificate – automatically yields a guaranteed interval for $P_f$ via the ambiguity mass $M_A$. This shifts the focus from heuristic accuracy improvements to verifiable certification, complementing rather than replacing existing multi-fidelity surrogates.

The pointwise error bound $| g(\mathbf{x}) - g^*(\mathbf{x}) | \leq B(\mathbf{x})$ is standard in validated numerics and a posteriori error estimation. In active learning for surrogate-based reliability analysis, it also serves as an informative bound for guiding the enrichment of the surrogate [55], [56], [57]. The marginal coverage guarantee $\mathbb{P}(| g(\mathbf{X}) - g^*(\mathbf{X}) | \leq B) \geq 1 - \alpha$ is the cornerstone of split conformal prediction. Neither of these forms is claimed as novel. Conformal [44], [45], [58] provides distribution-free coverage guarantees for regression and classification. We have previously studied the application of conformal prediction to reliability analysis in [46]. Section 4 shows how conformal prediction, scenario optimisation and direct stratified validation supply probabilistic certificates, and derives the corresponding brackets, including the allowance for miscoverage.

Bootstrap resampling [59] provides a versatile, non-parametric tool for quantifying the variability of statistical estimators due to finite data. A different statistical-based reformulation of the reliability problem is offered in [35], which frames it as a hypothesis test. Unlike the certificate-based framework presented here, both bootstrap and hypothesis-testing approaches yield only asymptotic or probabilistic statements; neither provides a deterministic guarantee or a pointwise error certificate.

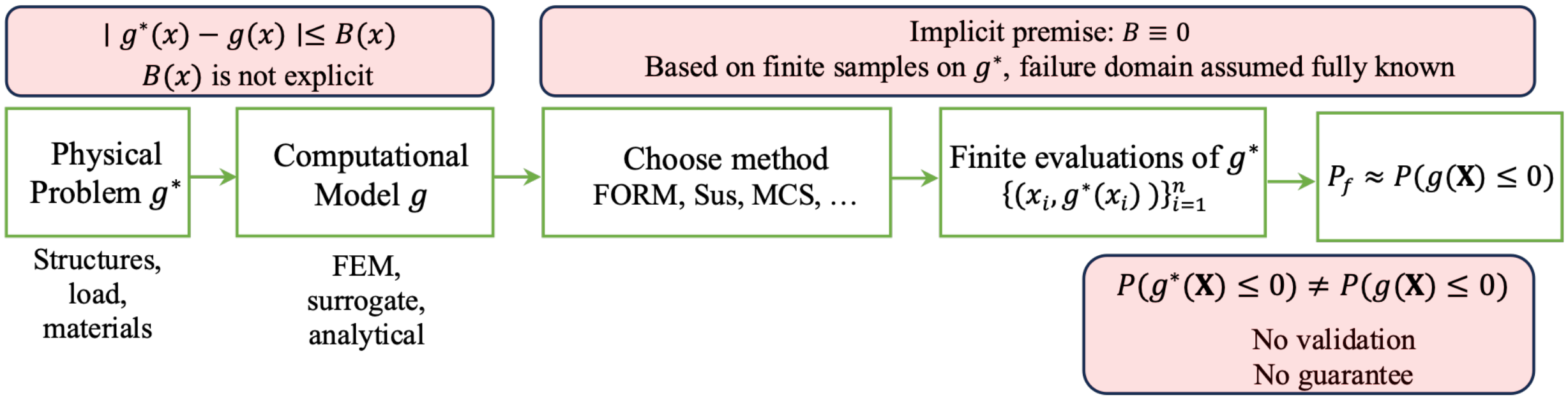

Figure 2. Classical reliability through the certified lens: $P_f$ is not guaranteed – any value in $[0, 1]$ is possible.

The main contribution of this study is a shift in perspective from estimation to certification. In light of the issues clarified above, we no longer produce a number whose correctness we can only hope for (the situation depicted in Figure 2); we develop a theory that produces an interval logically forced by the evidence.

This paper is Part I of a two-part series.  develops the mathematical foundation: what finite evaluations can and cannot guarantee, and what a certificate delivers. Part II shows how certificates are constructed in practice from different kinds of engineering knowledge.

Section 2 distinguishes statistical from structural certification, shows that classical reliability methods supply only the former, and proves the finite-data impossibility theorem. Section 3 develops the deterministic certificate framework that closes this gap. It formalizes the pointwise error certificate and the admissible class it induces, proves the attainable-set theorem establishing the certified interval, and derives the exact ambiguity decomposition that isolates the single unresolved quantity. The section then records the minimax optimality of the interval's midpoint under both absolute and squared loss, addresses targeted estimation of the remaining unknown inside the ambiguity region, and closes with a convergence theorem showing that tightening certificates collapse the certified interval to the true failure probability.

Section 4 extends the framework to probabilistic reliability guarantees through coverage-based methods, including scenario optimisation and split conformal prediction, and direct partitioned validation without requiring predictor coverage. It establishes expectation bounds and high-probability finite-sample reliability brackets. Section 5 demonstrates the framework by certifying classical FORM and SORM approximations on analytical test cases, illustrating the guaranteed intervals and the diagnostic role of the ambiguity mass. Section 6 concludes.

## 2. Finite data and probability estimation

Classical structural reliability methods generally produce an estimation of the failure probability, computed from a finite number of function evaluations. This section asks what such an estimate can be guaranteed to say about the true physical failure probability. The answer unfolds in two steps. First, classical methods already provide a form of certification that bounds the sampling error of an estimate for a fixed computational model; but this is insufficient for the true reliability problem, because it says nothing about the discrepancy between the model and reality. Second, as established by the finite-data impossibility theorem proved in this section, no finite amount of data can close that gap without additional structural input. The section therefore explains why classical reliability theory is incomplete, and establishes that certification is a necessity in any rigorous reliability analysis, not an optional refinement of classical estimation.

### 2.1 Statistical and structural certification

The failure probability

$$P_f = P_X(g^*(X) \leq 0) = \int_{\mathcal{X}} \mathbb{1}_{\{g^*(x) \leq 0\}} \, dP_X(x)$$

is determined by exactly two objects: the input distribution $P_X$ and the true performance function $g^*$. Uncertainty about either object represents a distinct source of epistemic uncertainty. In addition to these two sources, a reported estimate of the failure probability may be inaccurate because of finite-sample estimation error. Thus, three distinct sources of error must be distinguished: uncertainty in the input distribution, uncertainty in the true performance function, and finite-sample estimation error. These are fundamentally different sources of error, and a guarantee addressing one does not automatically control the others. For example, a conventional Monte Carlo confidence interval, when applied to a computational model, controls the sampling error in estimating that model’s failure probability. However narrow, it does not establish how closely that probability represents the reliability of the physical system.

Uncertainty in $P_X$ is addressed by imprecise-reliability approaches, including p-boxes and credal sets [48], [60], which replace a single input distribution with a family of admissible distributions.

The present study assumes a fixed, stipulated $P_X$ and develops guarantees for the other two sources: sampling error in numerical evaluation and discrepancy between the computational model and the true performance function. A reported reliability value is certified only against the sources of uncertainty covered by its guarantee.

Statistical certification addresses sampling error. For a fixed computational model $g$ and stipulated input distribution $P_X$, the failure probability

$$P_f(g) = P_X(g(X) \leq 0)$$

is a definite quantity. Given independent samples, statistical certification provides a probabilistic bound on the numerical error in estimating this quantity. This computational uncertainty decreases with additional sampling and, under standard consistency conditions, vanishes asymptotically.

Structural certification addresses model discrepancy. A deterministic structural certificate, based on analytical or validated numerical arguments, bounds the difference between the computational and true performance-function values at the same input:

$$| g(x) - g^*(x) | \leq B(x), \ \forall x \in \mathcal{X}. \qquad (2.1)$$

The pointwise certificate $B(x)$ bounds the discrepancy at each input $(x)$, thereby quantifying the admissible error in the computational representation of the true performance function. It identifies regions where the signs of $g$ and $g^*$ must agree and an ambiguous region where they may differ. A probabilistic structural certificate provides a weaker, population-level guarantee: it bounds the probability that the true performance-function value falls outside the certified interval under the stipulated input distribution:

$$P_X\left(| g(X) - g^*(X) | \leq B(X)\right) \geq 1 - \alpha. \qquad (2.2)$$

For a fixed pair $(g, B)$, (2.2) is a statement over a new input drawn from $P_X$. When the certificate is constructed from random data (D), the coverage statement must also account for the randomness of (D), either through a marginal guarantee or a high-confidence guarantee over repeated datasets, as developed in Section 4.

A structural certificate may therefore be deterministic or probabilistic, as developed in Sections 3 and 4, respectively. A deterministic pointwise certificate yields the reliability interval which contains the true failure probability with certainty. A probabilistic certificate provides coverage only in the probabilistic sense specified by its guarantee. Consequently, the resulting reliability bracket must account for possible coverage failures and is itself probabilistic rather than deterministic.

For a fixed valid pointwise certificate, the unresolved range of failure probabilities is $[P_c, P_c + M_A]$, with width $M_A$. Additional Monte Carlo sampling of $g$ can improve the numerical estimation of its endpoints but cannot reduce this structural width. Reducing it requires further structural knowledge or a tighter valid certificate. When the endpoints of a structural reliability interval are estimated by Monte Carlo, statistical margins are added around those endpoints to obtain a two-layer guarantee. This is developed in Section 3.3.

**Remark 2.1.** Imprecise-reliability methods typically represent uncertainty in the input distribution through a family $\mathcal{P}$, while treating the performance function as known. Structural certification addresses the complementary uncertainty: it restricts the unknown true performance function to an admissible class $H(g, B)$, while treating $P_X$ as fixed. These two perspectives can be combined when a deterministic pointwise certificate is available.

## 2.2 Statistical certification and its limit

For a fixed computational model $g$, crude Monte Carlo provides a statistical confidence statement for its failure probability

$$\Pr\left(\left|\hat{P}_f^{\,g} - P_X(g(X) \le 0)\right| \le \epsilon_N\right) \ge 1 - \delta, \tag{2.3}$$

where $\hat{P}_f^{\,g}$ is the estimated failure probability of $g$, and the probability is over the sampling procedure. This statement quantifies sampling uncertainty for the computational model. In reliability analysis, however, the quantity of interest in physical reliability is

$$P_f = P_X(g^*(X) \le 0),$$

Indeed,

$$\begin{aligned} |\hat{P}_f^{\,g} - P_f| \le{} & \left|\hat{P}_f^{\,g} - P_X(g(X) \le 0)\right| \\ & + \left|P_X(g(X) \le 0) - P_f\right|. \end{aligned} \tag{2.4}$$

The first term is sampling error and can be controlled statistically. The second is the discrepancy between the failure probabilities of the computational model and the true system. A statistical certificate for $g$ provides no bound on this term. Consequently, even a very narrow confidence interval for the computational model may be substantially displaced from the true failure probability.

For a fixed computational function $g$, Monte Carlo sampling from $P_X$ provides a statistical confidence bound for its failure probability, $P_X(g(X) \le 0)$. If a valid zero-error certificate, $B \equiv 0$, establishes that $g = g^*$, the same confidence statement applies to the true failure probability $P_f$. The model discrepancy then vanishes, and the remaining uncertainty is entirely due to sampling. This conclusion, however, relies on knowing that the computational model represents the true system.

Theorem 2.1 shows why such agreement cannot generally be established from finite evaluations alone. For an atomless input distribution and an unrestricted class of continuous performance functions, any finite set of exact evaluations is consistent with alternative functions whose failure probabilities are arbitrarily close to zero and one. Consequently, finite evaluations alone cannot justify $B \equiv 0$, or establish any nontrivial deterministic interval guaranteed to contain the failure probability of every function consistent with the observations.

Statistical certification therefore quantifies how accurately the failure probability of a specified function is known; it does not control the discrepancy between that function's failure probability and the true one. Theorem 2.1 further shows that finite evaluations alone cannot generally resolve this discrepancy through a nontrivial deterministic reliability guarantee. Addressing this gap requires additional structural information (Section 3) or probabilistic reliability guarantees under explicit sampling assumptions (Section 4).

## 2.3 The Finite-Data Impossibility Theorem

Section 2.2 identified the model discrepancy as an uncertainty that statistical certification for a computational model does not control. The following theorem makes the limitation of finite evaluations precise.

Let $X \sim P_X$ satisfy $P_X(X = x) = 0$ for every $x$ (atomless), and $D_n$ be any finite set of exact evaluations of the true performance function $D_n = \{(x_i, y_i)\}_{i=1}^n,\ y_i = g^*(x_i),\ i = 1, \ldots, n.$ For any finite dataset $D_n$, admissible models consistent with it can produce failure probabilities arbitrarily close to both $0$ and $1$.

**Theorem 2.1.** Let $X \sim P_X$ be atomless, and let $D_n$ be any finite set of observations with $y_i = g^*(x_i)$ for some continuous function $g^*: \mathbb{R}^d \to \mathbb{R}$. Then for every $\varepsilon > 0$ there exist continuous functions $g_1, g_2: \mathbb{R}^d \to \mathbb{R}$ satisfying

$$g_1(x_i) = g_2(x_i) = y_i, \; i = 1, \ldots, n,$$

such that $P_X(g_1(X) \leq 0) \geq 1 - \varepsilon$ and $P_X(g_2(X) \leq 0) \leq \varepsilon$.

Consequently, no interval that depends only on $D_n$ can be guaranteed to contain $P_f$ unless its width is at least one. In particular, the failure probability cannot be determined to any nontrivial accuracy from finite data alone.

A complete constructive proof is given in Appendix.

Theorem 2.1 shows that no nontrivial bound on $P_f$ can be obtained from the data alone; additional knowledge is required — whether of $g^*$ itself, or of the process by which the data were generated. In this study, it is encoded as a certificate, and the reliability method itself does not automatically supply it; the practitioner must supply it, on the basis of knowledge and verifiable evidence. Such a certificate is not assumed to exist for every conceivable problem; its availability is the essential input the practitioner must provide (Part II develops these construction pathways for both the deterministic and probabilistic forms).

Once $B$ is in hand, the failure probability is confined to the certified interval $P_f \in [P_c, \; P_c + M_A]$ defined and discussed in Section 3. The width of this interval is the ambiguity mass, and it shrinks to zero as $B$ tightens. Everything the practitioner can prove about the model's error is thus converted, without further evaluations of the physical performance function, into a guaranteed bound on the true failure probability. In the absence of such a certificate, silent assumptions yield a point estimate whose distance from the true failure probability cannot be bounded from the available evidence.

## 2.4 Implications for classical reliability methods and surrogate approaches

Theorem 2.1 has direct consequences for how classical reliability methods and surrogate approaches should be interpreted within the proposed framework. Any method that produces a nontrivial bound on $P_f$ must draw on knowledge beyond the data, and this knowledge takes different forms depending on the method. Some existing methods admit a certificate of the required kind; others do not.

For Monte Carlo simulation to yield a certified statement about $P_f$, two inputs are required: the input distribution $P_X$, which specifies the sampling process and licenses the sampling inference, and a certificate which licenses the transfer from the model's failure probability to the physical one. The first is a specification of the sampling process; the second is a claim about the model's fidelity to reality. When both inputs are supplied, $B \equiv 0$ drives the ambiguity mass to zero, the certified interval of Monte Carlo simulation collapses to $P_f$, and only sampling error remains.

For FORM and SORM, such certificates can be constructed, as Section 5 shows by deriving them from Taylor remainder bounds.

Importance sampling and subset simulation cannot supply a certificate of this kind. Both can miss a region of the failure set — importance sampling when the proposal does not dominate $P_X$ there, subset simulation when its chains fail to explore every component of an intermediate failure set, in which case the product of conditional probabilities no longer targets $P_f$. The resulting error is bounded in principle but depends on the failure geometry itself, and without prior knowledge of that geometry no nontrivial bound on it can be obtained.

Surrogate-based methods also require a certificate of the same kind. When no such certificate is available, the surrogate's output carries the same limitation as importance sampling or subset simulation.

Part II of this series develops the required certification mechanisms, showing how certified models can be constructed and used in practice.

The remainder of this paper develops the machinery to study deterministic and the probabilistic structural certificates. They bound the model–reality gap rather than sampling error, and differ only in the strength of the guarantee they carry.

## 3. Deterministic structural certificates

Section 2 established that, using only finite data, no reliability method can bound the failure probability to any interval narrower than $[0,1]$. This section develops the minimal additional input — a pointwise error certificate — that closes this gap.

We formalize the pointwise error certificate, define the admissible class of functions consistent with it, and show how the certificate partitions the input space into regions where the failure status is certified and a region where it is not, yielding a certified interval that provably contains the true failure probability. The section then develops the consequences of that result, including minimax optimality of the interval's midpoint (as a single-number probability estimate), targeted estimation of the remaining unknown quantity, and convergence of the certified interval as the certificate tightens.

### 3.1 The certificate and the admissible class

The pointwise error certificate and the admissible class of functions it induces are the two central objects of the deterministic theory developed below. Together with two standing regularity conditions, they form the foundation on which the certified interval is built. Throughout, $X \sim P_X$ is a continuously distributed random vector on $\mathbb{R}^d$ — that is, $P_X(X = x) = 0$ for every $x \in \mathbb{R}^d$.

Let $g^*: \mathbb{R}^d \to \mathbb{R}$ denote the true, physically exact performance function, with failure defined by $g^*(X) \leq 0$, and let $g: \mathbb{R}^d \to \mathbb{R}$ be a computable model or surrogate of $g^*$ — a finite-element discretization, an analytical approximation, an empirical regression, or a data-driven model.

A pointwise error certificate for $g$ is defined as a function $B: \mathbb{R}^d \to [0, \infty)$ satisfying

$$| g(x) - g^*(x) | \leq B(x) \quad \forall x \in \mathbb{R}^d. \tag{3.1}$$

The pair $(g, B)$ will be called a certified model, and the induced admissible class is

$$\mathcal{H}(g, B) = \{h: \mathbb{R}^d \to \mathbb{R} \text{ measurable} : \ | h(x) - g(x) | \leq B(x) \quad \forall x\}. \tag{3.2}$$

Here, the admissible class $\mathcal{H}(g, B)$ is the collection of all functions $h$ (taking inputs in $\mathbb{R}^d$ and returning real numbers) such that at every input $x$, the value $h(x)$ stays within $B(x)$ of the surrogate $g(x)$. By construction, $g^* \in \mathcal{H}(g, B)$, but its exact location within this set is unknown.

The proposed definition is a pointwise, deterministic statement that clarifies once $g$ and $B$ are fixed, $g^*(x)$ lies in $[g(x) - B(x),\ g(x) + B(x)]$ for every $x$, with certainty. This is different in kind from a probabilistic certificate, which guarantees $| g(X) - g^*(X) | \leq B$ only with marginal probability over the randomness of a calibration set and a future input $X$. The deterministic case is developed here; the probabilistic case is treated in Section 4 and studied in [46] with more detail.

The framework does not require a particular method for constructing $B$. The availability of a valid certificate is the essential input the practitioner must supply. Section 5 illustrates this by constructing explicit certificates for the classical FORM and SORM surrogates; a detailed treatment is presented in Part II of this series.

We adopt two standing regularity conditions, in force throughout Sections 3 and 4:

**R1:** $g^*$ is continuous and $P_X(g^*(X) = 0) = 0$.

**R2:** $P_X(| g(X) |= B(X)) = 0$ — the certificate boundary carries no probability mass. This is a standing assumption, to be verified for the specific pair $(g, B)$ at hand.

## 3.2 The Attainable-set Theorem and the certified interval

This subsection partitions the input space into three regions according to what the certificate permits. It then establishes the paper's central deterministic result — the exact identified set for the failure probability — by showing that the set of failure probabilities consistent with the certificate is precisely a closed interval whose width equals the probability mass of the unresolved region.

Consider a certified model $(g, B)$ satisfying (3.1). For every $x$, since $B(x) \geq 0$, exactly one of the following holds:

$$
\begin{aligned}
S^+ &= \{x: g(x) > B(x)\}, \\
A &= \{x: | g(x) |\leq B(x)\}, \\
S^- &= \{x: g(x) < -B(x)\}.
\end{aligned} \tag{3.3}
$$

These three regions partition $\mathbb{R}^d$, and therefore $P_X(S^+) + P_X(A) + P_X(S^-) = 1$.

The certificate justifies the resulted labels:

if $g(x) > B(x)$ then $g^*(x) \geq g(x) - B(x) > 0$ (certainly safe);

if $g(x) < -B(x)$ then $g^*(x) \leq g(x) + B(x) < 0$ (certainly failed);

on $A$, the enclosing interval straddles zero and the sign of $g^*(x)$ is undetermined.

Then, we define the ambiguity mass as

$$M_A = P_X(X \in A) = P_X(| g(X) |\leq B(X)), \tag{3.4}$$

and the probability of the certainly-failed region

$$P_c = P_X(g(X) \leq -B(X)). \tag{3.5}$$

Both are computable from $(g, B)$ without further evaluation of $g^*$. Because the certificate boundary is $P_X$-null (condition **R2**), $P_c = P_X(S^-)$ exactly, and therefore

$$P_c + M_A + P_X(S^+) = 1, \text{ i.e. } P_c + M_A \leq 1. \tag{3.6}$$

**Theorem 3.1.** Under the assumptions of Sections 3.1–3.2, the attainable set is

$$\mathcal{P}_{\text{att}}(g, B) := \{P_X(h(X) \leq 0): h \in \mathcal{H}(g, B)\} = [P_c, \ P_c + M_A]. \tag{3.7}$$

A proof is given in Appendix. It establishes both containment (every $h \in \mathcal{H}(g, B)$ yields a failure probability in $[P_c, P_c + M_A]$) and attainability (every value in the interval is achieved by some admissible $h$).

The attainability direction of Theorem 3.1 forecloses any single-number estimate of the failure probability. Since every value in $[P_c, P_c + M_A]$ is achieved by some admissible function, and no value outside the interval is, there exist — for any claimed point estimate $\hat{p} \in [P_c, P_c + M_A]$ — admissible functions $h_1, h_2 \in \mathcal{H}(g, B)$ with

$$P_X(h_1(X) \leq 0) \neq P_X(h_2(X) \leq 0),$$

both consistent with the certificate and the training data. If a practitioner reports $\hat{p}$, there is therefore another model — equally admissible, equally consistent with every piece of evidence available — that produces a different failure probability. Nothing in the certificate distinguishes the two. Consequently, no point estimate can be certified as *the* failure probability without additional information beyond the certificate; only the interval $[P_c, P_c + M_A]$ is logically forced by the evidence.

**Corollary 3.1.** $A$ is the smallest set on which the certificate cannot determine the sign of $g^*$ (minimality of $A$). Formally, up to a set of inputs that never occur (probability zero),

$$A = \{x: \exists\, h_1, h_2 \in \mathcal{H}(g, B) \text{ with } h_1(x) > 0, h_2(x) < 0\}. \tag{3.8}$$

Consequently, for any measurable $R$ whose complement has sign fixed by the certificate over all $h \in \mathcal{H}(g, B)$, $P_X(A \setminus R) = 0$.

The complete proof is given in Appendix.

**Corollary 3.2.** The failure probability admits the exact decomposition

$$P_f = P_c + M_A\, \theta_A,$$

$$\theta_A := P_X(g^*(X) \leq 0 \mid X \in A) \text{ for } M_A > 0, \tag{3.9}$$

When $M_A = 0$, the product $M_A \theta_A$ vanishes for every $\theta_A \in [0, 1]$, so the decomposition reduces to $P_f = P_c$.

A proof is given in Appendix.

Corollary 3.2 recovers the containment claim of Theorem 3.1 by an independent route. Here, its main purpose is to isolate $\theta_A$ as the sole unresolved quantity. Given the certificate, $P_c$ and $M_A$ are computable, and the only unknown is the conditional failure fraction inside $A$. Sections 3.5 develops the consequences.

### 3.3 Estimation of the certified quantities

This subsection computes $P_c$ and $M_A$, defined in (3.4)–(3.5), by Monte Carlo sampling of the model $g$. Because $g$ is inexpensive to evaluate, large samples are feasible, and the resulting estimates carry a statistical margin, distinct from the structural width $M_A$ itself. This echoes the statistical/structural separation of Section 2.1; $M_A$ is irreducible by sampling, whereas the estimation margins around $\hat{P}_c$ and $\widehat{M}_A$ shrink with increasing sample size.

Write $\hat{P}_c$ and $\widehat{M}_A$ for the sample estimates of $P_c$ and $M_A$. Let $\epsilon_c$ be such that $| \hat{P}_c - P_c | \leq \epsilon_c$ with probability at least $1 - \delta_c$, and let $\epsilon_A$ be such that $\widehat{M}_A \geq M_A - \epsilon_A$ with probability at least $1 - \delta_A$. That is, $\epsilon_c$ is a two-sided margin on $\hat{P}_c$, while $\epsilon_A$ is a one-sided upper margin on $\widehat{M}_A$. With both margins included, the certified interval reads, with probability at least $1 - \delta_c - \delta_A$ over the sampling of $g$,

$$P_f \in [\, \hat{P}_c - \epsilon_c, \hat{P}_c + \widehat{M}_A + \epsilon_c + \epsilon_A \,]. \tag{3.10}$$

The lower endpoint follows from $\hat{P}_c - P_c \leq \epsilon_c$; the upper endpoint follows from $P_c - \hat{P}_c \leq \epsilon_c$ together with $M_A - \widehat{M}_A \leq \epsilon_A$; the joint confidence level $1 - \delta_c - \delta_A$ follows by the union bound.

Throughout the remainder of the paper, we treat the sampling of $g$ as effectively exact — justified because $g$ is cheap to evaluate relative to $g^*$ — and report certified intervals of the simpler form

$$P_f \in [\, \hat{P}_c, \hat{P}_c + \widehat{M}_A \,]. \tag{3.11}$$

Figure 3 summarizes the geometric content of the subsection. For notational simplicity, we subsequently suppress the hats and write $P_c, M_A$ for the computed estimates, with the sampling margins of (3.10) understood to apply. This simplification concerns only the inexpensive sampling of $g$ for estimating $P_c$ and $M_A$; it does not apply to evaluations of $g^*$ inside the ambiguity region, which are treated separately in Section 3.5.

### 3.4 Minimax optimality of the midpoint estimator

The certified interval provides a rigorous range for the possible failure probability, but a practitioner may nevertheless be required to report a single number: *given only the certified interval, what is the best point estimate, and how large a worst-case error must be accepted?* The answer is the midpoint of the interval, with worst-case absolute error equal to half the ambiguity mass, and this result is optimal in the minimax sense.

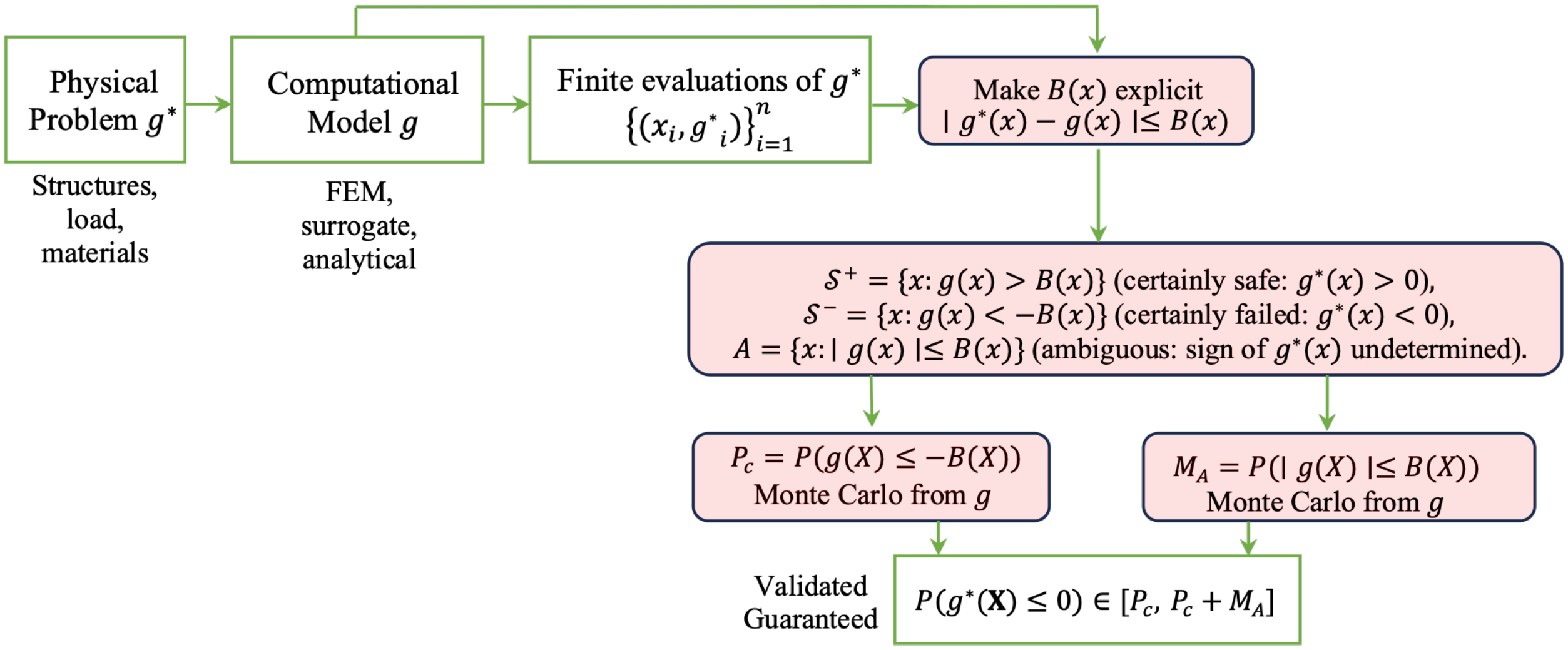

Figure 3. Certified reliability analysis. The interval $[P_c, P_c + M_A]$ contains $P_f$ with certainty.

**Theorem 3.2.** Let $\hat{P}_f$ be any deterministic estimator depending only on $(g, B, D_n)$ — that is, not on any evaluation of $g^*$ inside $A$. Then

$$\sup_{h \in \mathcal{H}(g,B)} | \hat{P}_f - P_X(h(X) \leq 0) | \geq \frac{M_A}{2}, \tag{3.12}$$

with equality attained uniquely by the midpoint estimator

$$\hat{P}_f^{\text{mid}} = P_c + \frac{M_A}{2}. \tag{3.13}$$

**Proof.** By Theorem 3.1, the attainable set is an interval of length $M_A$. For any fixed scalar estimate $a$, the worst-case absolute error over this interval is $\sup_{p \in [P_c, P_c + M_A]} | a - p |$, which is minimized by placing $a$ at the midpoint, giving value $M_A/2$. Uniqueness follows because for any $a \neq P_c + M_A/2$, either $a < P_c + M_A/2$, in which case $| a - (P_c + M_A) | > M_A/2$, or $a > P_c + M_A/2$, in which case $| a - P_c | > M_A/2$. Hence any other estimate does strictly worse at one endpoint. See Appendix.

The theorem gives the interpretation that $M_A/2$ is the smallest possible worst-case absolute error of any deterministic point estimate based only on the current certified model. This is different from concluding that the midpoint is statistically optimal under a probability model. Here, no prior distribution on the unknown target function is used. The result is purely minimax and follows from the information encoded by the certificate. The midpoint should therefore be regarded as an optimal worst-case point summary, not as a replacement for the certified interval itself. Whenever certification is the primary objective, the interval $[P_c, P_c + M_A]$ contains strictly more information than the midpoint alone.

The midpoint is also optimal under squared-error loss. For any estimator $\hat{P}_f$ depending only on $(g, B, D_n)$,

$$\sup_{h \in \mathcal{H}(g,B)} \mathbb{E}_h[\left(\hat{P}_f - P_X(h(X) \le 0)\right)^2] \ge \frac{M_A^2}{4}, \tag{3.14}$$

with equality attained by the same midpoint $\hat{P}_f^{\text{mid}} = P_c + M_A/2$. The proof is a two-point lower-bound argument, given in Appendix: consider the two extremal admissible functions $h_0, h_1 \in \mathcal{H}(g,B)$ attaining $P_X(h_0 \le 0) = P_c$ and $P_X(h_1 \le 0) = P_c + M_A$ (their existence follows from Theorem 3.1); since the estimator sees only $(g, B, D_n)$, its distribution is the same under both, and averaging the squared losses gives the stated bound. Absolute-error minimax risk is $M_A/2$; squared-error minimax risk is $M_A^2/4$; the midpoint is simultaneously optimal for both. These bounds are distribution-free and do not require a prior model for the unknown target function.

## 3.5 Targeted estimation of the unresolved failure fraction

This subsection shows how targeted sampling of the true performance function inside $A$ provides a statistical estimate of $\theta_A = P_X(g^*(X) \le 0 \mid X \in A)$, and hence a refined point estimate of the failure probability (since $P_f = P_c + M_A\theta_A$), converging at the standard Monte Carlo rate.

Conditional on the certified model $(g, B)$, the quantities $P_c$ and $M_A$ are treated as fixed: while the certificate is held fixed, sampling inside $A$ leaves $M_A$ unchanged and refines only the estimate of the unresolved failure fraction. Reduction of the deterministic interval $[P_c, P_c + M_A]$ requires a genuinely tighter certificate—a separate step treated in Section 3.6.

Draw $N_A$ i.i.d. samples $X_1^A, \ldots, X_{N_A}^A$ from the conditional law of $X$ given $X \in A$ (for example, by rejection sampling using $g$ and $B$), evaluate $g^*$ at each, and set $I_j = 1\{g^*(X_j^A) \le 0\}$. Then

$$\hat{\theta}_A = \frac{1}{N_A} \sum_{j=1}^{N_A} I_j \ \text{ is unbiased for } \theta_A, \tag{3.15}$$

$$\hat{P}_f^{\text{ref}} := P_c + M_A\hat{\theta}_A \text{ is unbiased for } P_f,$$

with

$$\text{Var}\left(\hat{P}_f^{\text{ref}}\right) = M_A^2 \frac{\theta_A(1-\theta_A)}{N_A} \le \frac{M_A^2}{4N_A}. \tag{3.16}$$

By Hoeffding’s inequality applied to $\hat{\theta}_A - \theta_A$, for any $\delta \in (0,1)$, the interval

$$[\max\{P_c,\ P_c + M_A(\hat{\theta}_A - \varepsilon)\}, \min\{P_c + M_A, P_c + M_A(\hat{\theta}_A + \varepsilon)\}] \tag{3.17}$$

With $\varepsilon = \sqrt{\frac{\ln(2/\delta)}{2N_A}}$ contains $P_f$ with probability at least $1 - \delta$.

Since $g^*$ is evaluated directly inside $A$, the sub-problem of estimating $\theta_A$ carries no structural uncertainty; its certificate is trivially $B = 0$. The only uncertainty in $\theta_A$ is statistical, and it vanishes as $N_A \to \infty$. Consequently the probabilistic interval (3.17) collapses to $P_f$ as $N_A \to \infty$:

$$[\max\{P_c,\ P_c + M_A(\hat{\theta}_A - \varepsilon)\}, \min\{P_c + M_A, P_c + M_A(\hat{\theta}_A + \varepsilon)\}] \ \longrightarrow \ [P_f, P_f].$$

Here, the deterministic interval $[P_c, P_c + M_A]$ is a statement about what the certificate $(g, B)$ permits; it holds with certainty, for every admissible $h \in H(g, B)$, and its width $M_A$ is irreducible by sampling. The probabilistic interval (3.17) is a statement about $g^*$ specifically; it holds with probability $1 - \delta$, and its width $2M_A\varepsilon$ shrinks at the Monte Carlo rate and is narrower than $M_A$ whenever $N_A > 2\ln(2/\delta)$.

Before any evaluation inside $A$, the worst-case error of the best point estimate is exactly $M_A/2$ (Theorem 3.2). After $N_A$ targeted samples, the refined estimator has standard deviation at most $M_A/(2\sqrt{N_A})$, and with probability at least $1 - \delta$ its error is at most $M_A\sqrt{\ln(2/\delta)/(2N_A)}$, which is smaller than $M_A/2$ once $N_A > 2\ln(2/\delta)$. The error then falls at the standard Monte Carlo rate.

Sampling from $P_X(\cdot \mid A)$ by rejection costs about $1/M_A$ cheap evaluations of $(g, B)$ per accepted sample and no evaluation of $g^*$.

This does not contradict the finite-data impossibility theorem (Theorem 2.1). That theorem concerns what data alone can achieve; here, the certificate supplies the structural input the theorem requires. Given the certificate, the only unresolved quantity is the scalar $\theta_A$, and evaluations of $g^*$ inside $A$ estimate it directly.

**Remark 3.1.** The strategy of concentrating sampling effort where it is most informative, rather than spreading it uniformly over $P_X$, is the same guiding idea behind classical importance sampling. The classical importance sampling and proposed approach differ, however, precisely where a guarantee is won or lost.

Classical importance sampling replaces $P_X$ with a proposal $q$ chosen to concentrate mass near the failure region, correcting for the change of measure with the likelihood ratio $p/q$. This estimator is unbiased provided $q$ dominates $P_X$ wherever $g^* \leq 0$ — but that condition is a statement about the unknown failure set itself, and so cannot be verified before the analysis is run: a proposal that misses part of the true failure region yields a silently biased estimate, with nothing in the output to signal the problem. Even when the proposal has full support, a poor match to the failure geometry can leave the weights $p/q$ heavy-tailed, so that a finite sample understates its own reported confidence interval without the point estimate itself being at fault.

The refinement above avoids both failure modes, because it proposes nothing. The set $A$ is not a guess at where $g^* \leq 0$; it is derived directly from the certificate and is exactly the smallest region that can contain any disagreement about the sign of $g^*$ (Corollary 3.1). Every point outside $A$ is already resolved with certainty, so $A$ is guaranteed, not hoped, to contain the entire boundary the analysis remains uncertain about. Sampling from $P_X(\cdot \mid X \in A)$ therefore requires no reweighting: $\hat{\theta}_A$ is a plain average of a $\{0, 1\}$-valued indicator, unconditionally unbiased for any $M_A > 0$, with a Hoeffding interval that is automatically valid rather than contingent on the tail behavior of a likelihood ratio. Where importance sampling must approximate the region of interest from the outside, on a guess, $A$ is instead computed exactly from information already in hand.

This is the statistical–structural distinction of Section 2.1. Classical importance sampling offers only statistical certification under a fixed model, whereas the refinement above inherits a structural certificate and therefore does not need to guess the failure region.

## 3.6 Convergence of the certified estimator

If a sequence of valid certificates shrinks to zero almost everywhere, the ambiguity mass vanishes and the certified interval collapses to the true failure probability. The result is conditional on each certificate in the sequence being genuinely valid.

**Theorem 3.3.** Let $\{(g_n, B_n)\}_{n \geq 1}$ be a sequence of certified models satisfying

$$| g_n(x) - g^*(x) | \leq B_n(x) \; \forall x, n \geq 1, \tag{3.18}$$

with $B_n(X) \to 0$ for $P_X$-almost every $X$ and $P_X(g^*(X) = 0) = 0$. Writing $M_{A,n} := P_X(| g_n(X) | \leq B_n(X))$ and $P_{c,n} := P_X(g_n(X) \leq -B_n(X))$, we have

$$M_{A,n} \to 0 \text{ and } P_{c,n} \to P_f. \tag{3.19}$$

Consequently, the certified interval $[P_{c,n},\ P_{c,n} + M_{A,n}]$ collapses to the $P_f$.

A proof is given in Appendix.

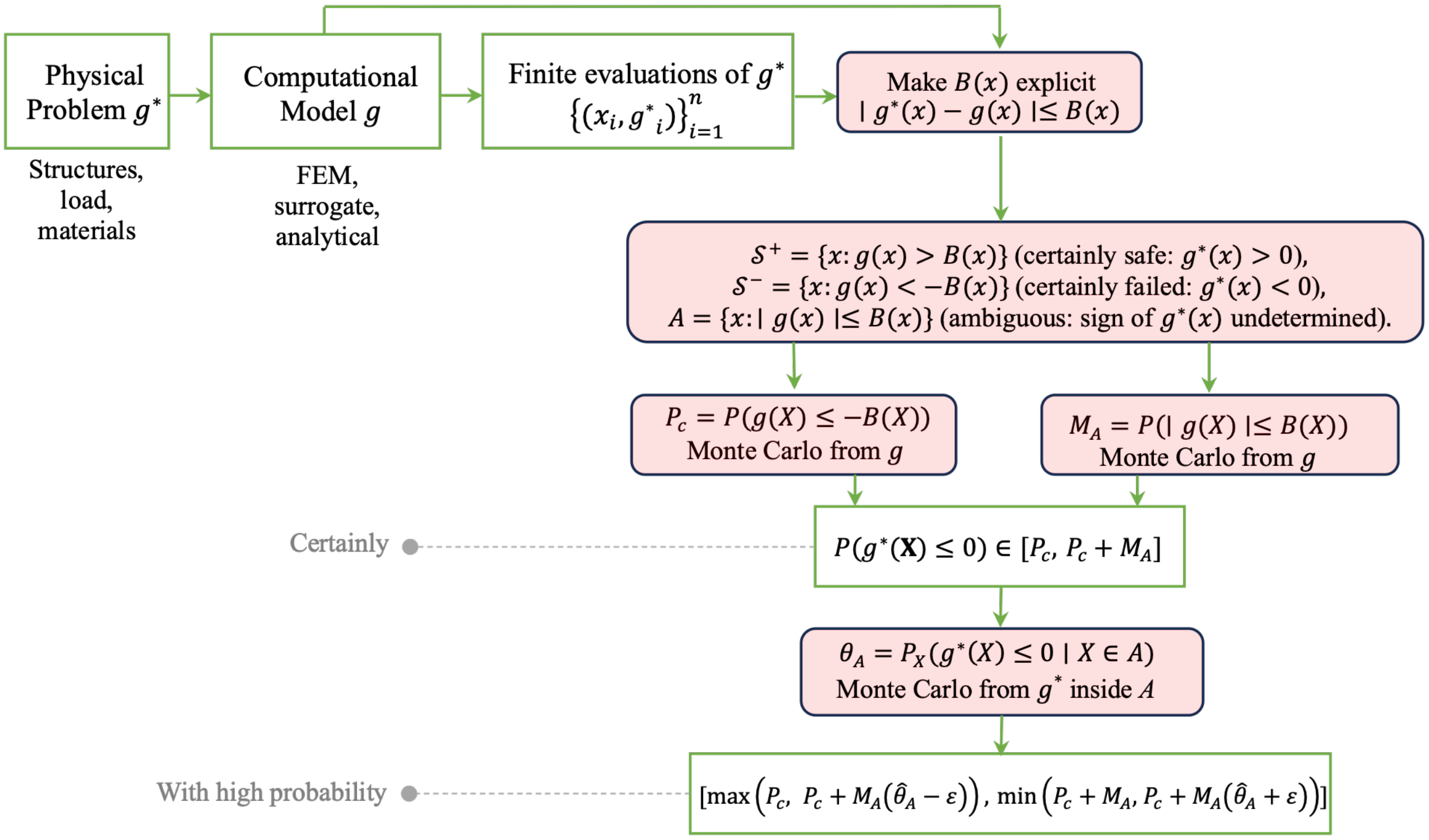

Figure 4. Certified reliability analysis with sampling inside $A$. In the limit $N_A \to \infty$, $\hat{P}_f^{\text{ref}} \to P_f$ almost surely.

## 4. Probabilistic structural certificates

Sections 2 and 3 certify the failure probability through a validated pointwise bound

$$| g_n(x) - g^*(x) | \leq B(x) \; \forall x \in \mathcal{X}. \tag{4.1}$$

which gives an interval containing true $P_f$ with certainty. But (4.1) is a structural statement about the $g^*(x)$, and for black-box solvers and data-driven surrogates it often cannot be justified. This section asks what can still be certified about $P_f$ when (4.1) is unavailable.

We begin with a question that practitioners routinely ask and that frames the rest of this section: can a surrogate- or sampling-based method estimate or certify a rare-event probability from very few evaluations of the black box? For example, can $P_f = 10^{-6}$ be established from 1000 function calls, as is sometimes suggested for surrogate, importance sampling, subset simulation and related methods? For an unrestricted black-box function the answer is no: a few evaluations cannot certify a rare-event probability to a comparably small error. Probabilistic bounds are possible under explicit sampling assumptions, but their resolution is limited by the number of evaluations. Three results, taken together, answer the question.

1. The *value* is not identifiable by the data. Theorem 2.1 gives, for any finite set of exact evaluations, continuous functions that agree with all of them and whose failure probabilities are arbitrarily close to 0 and arbitrarily close to 1. Whatever bracket of length $\lambda < 1$ is reported, at least one of these functions has its failure probability outside it. Hence no such bracket is guaranteed to contain $P_f$ with certainty uniformly over the unrestricted class.
2. In probabilistic setting, independent sampling has a quantifiable resolution cost. Theorem 4.1(b) shows that two functions differing only on a region of probability $p$ produce identical datasets under $n$ independent evaluations from $P_X$ whenever the sample misses that region, an event of probability $(1-p)^n$.

For $p = 10^{-6}$ and $n = 1000$, this probability is approximately $0.9990005$. Thus, in about 99.9% of experiments, a function with $P_f = 0$ and a function with $P_f = 10^{-6}$ yield identical data, and no procedure can distinguish them on that event. The same overlap limits point estimation: over these two functions, every estimator has worst-case expected absolute error at least $(p/2)(1-p)^n \approx 5 \times 10^{-7}$, approximately half the gap between the two failure probabilities (Theorem 4.1(d)). Resolving failure-probability differences of order $\tau$ at fixed confidence requires evaluations of order $1/\tau$; for $\tau = 10^{-6}$ this is of order $10^6$ evaluations, not $10^3$.

3. Adaptive designs do not escape the cost. Any procedure that attains its stated confidence over a class admitting local modifications of the performance function, adaptive or not (importance sampling, subset simulation and active learning are adaptive), needs of order $1/\tau$ evaluations at fixed confidence to resolve $P_f$ to width $\tau$ (Theorem 4.1(c)). For $p_0$, certifying that failure is rare (an upper limit) costs of order $(1-p_0)/\tau$ evaluations, and certifying that it exists (a lower limit) only $p_0/\tau$.

A meaningful guarantee therefore needs information beyond the evaluations, of one of two kinds:

- A restriction of the admissible functions, that excludes the indistinguishable alternatives. The certificate then rests on that assumption. Part II develops this approach.
- A premise on how the data are produced, which controls the statistical uncertainty directly. The width of the interval is then paid for in evaluations, and the certificate rests on the sampling premise and the stipulated input distribution, not on knowledge of $g^*$. This section develops this second kind.

A probabilistic certificate is a statement about the procedure. In such a setting, a single run may miss $P_f$, but over repeated analyses with fresh random data, the bracket contains $P_f$ with at least the stated probability (the high-confidence form), or its endpoints bound $P_f$ on average (the expectation-level form, which is weaker and not itself a confidence statement).

In the following subsections, a population-coverage guarantee for an interval predictor is transferred into a reliability bracket. Scenario optimization and split-conformal prediction provide the coverage premise. Section 4.5 extends the targeted estimation of Section 3.5 to partitions without certified failure status.

Throughout, $g^*$ is the fixed true performance function, chosen before any data are drawn; $X \sim P_X$ is the random input in the input space $\mathcal{X}$; $P_f = P_X(g^*(X) \leq 0)$. Probabilities over training, calibration or validation data refer to the randomness of those data, and $P_X$ refers to a new input. An interval predictor built from a dataset $D$ is $I_D(x) = [L_D(x), U_D(x)]$ with $L_D \leq U_D$; it is meant to contain $g^*(x)$. With the disjoint boundary convention of Section 3, the input space is partitioned into

$$S_D^- = \{U_D \leq 0\}, \qquad A_D = \{L_D \leq 0 < U_D\}, \qquad S_D^+ = \{L_D > 0\}$$

with probabilities

$$P_c(D) = P_X(S_D^-), \qquad M_A(D) = P_X(A_D), \qquad w_+(D) = P_X(S_D^+) = 1 - P_c - M_A$$

and $P_u(D) = P_c(D) + M_A(D) = P_X(L_D \leq 0)$. Where the interval contains $g^*$, the failed and safe classifications are correct; the ambiguous class is unresolved. $\tau$ is the target width of a bracket and $\epsilon$ the miscoverage allowance. Confidence-failure probabilities are written $\delta$ with subscripts:

- $\delta$ is for a coverage premise, so the validity level in Section 4.1 is $1 - \delta$.
- $\delta_{MC}$ is the Monte Carlo margin.

- $\delta_{sc}$ and $\delta_{conf}$ are the values delivered by scenario optimisation and the conformal conversion.
- In Section 4.5, $\delta_v$ and $\delta_w$ are for validation and mass estimation.
- $\gamma$ is the resolution failure probability of Section 4.1.

## 4.1 Probabilistic guarantees and their evaluation cost

Write $\theta(g) = P_X(g(X) \leq 0)$, so that $P_f = \theta(g^*)$. Theorem 2.1 concerns what can be ruled out from a given dataset: whatever nontrivial interval $I(D)$ (of length below one) is reported, some function consistent with $D$ has its failure probability outside $I(D)$. That function is constructed after $D$ is seen.

A probabilistic certificate asks for less: for each fixed function $g$ in the stipulated admissible class $\mathcal{H}$, chosen before the data are drawn,

$$P_D\big(\theta(g) \notin I(D)\big) \leq \delta, \qquad g \in \mathcal{H}.$$

It rests not on pointwise knowledge of $g^*$ but on knowledge of how the data were produced, together with control of data reuse.

In contrast with deterministic case, such guarantees are not free. Theorem 4.1 is the probabilistic counterpart of Theorem 2.1 which shows that even a probabilistic bracket of width $\tau$ needs of the order of $1/\tau$ evaluations of the true model, unless validated knowledge rules out hidden failure regions.

It applies to every method, so we first define what a method is. A method evaluates $g$ at up to $n$ inputs, each query returning $g(x)$; inputs may be chosen adaptively from earlier results and auxiliary randomness, covering Monte Carlo, importance sampling, subset simulation, line sampling, active learning and others. The complete experiment transcript $D_n$ consists of the queried inputs, their observed values, and the algorithm's internal randomization (equivalently, enough information to determine the interval it returns); when the true function is $g$, its law is $Q_g$. A procedure maps $D_n$ to an interval $I_n(D_n)$ for $\theta(g)$, and is *valid at level* $(1 - \delta)$*-under* $g$ if $Q_g\{\theta(g) \in I_n(D_n)\} \geq 1 - \delta$. An upper limit $\bar{\theta}_n$ is valid if $Q_g\{\theta(g) \leq \bar{\theta}_n\} \geq 1 - \delta$, and a lower limit $\underline{\theta}_n$ if $Q_g\{\theta(g) \geq \underline{\theta}_n\} \geq 1 - \delta$.

Two functions $g_a, g_b$ cannot be told apart insofar as the laws $Q_a, Q_b$ of their transcripts coincide. Their total-variation distance is

$$\| Q_a - Q_b \|_{\mathrm{TV}} = \sup\nolimits_E | Q_a(E) - Q_b(E) |, \quad (4.2)$$

so $1 - \| Q_a - Q_b \|_{\mathrm{TV}}$ is the mass the two experiments share — how often the transcripts are identical — and the larger it is, the less any procedure can separate $g_a$ from $g_b$. Non-evaluation auxiliary information and internal randomization must be generated independently of $g$—equivalently, they must have the same joint law with the queried inputs under the competing functions; otherwise the overlap must be computed from the full experiment laws.

We present the theorem in four parts to answer four practical questions:

- Part (a): If two candidate true functions can produce the same data, how wide must a valid interval be?
- Part (b): how many random samples are needed to certify a failure probability?
- Part (c): can adaptive or proposal-based sampling do better? Do methods that choose evaluation points cleverly (importance sampling, active learning, sequential refinement) avoid the cost found in (b)?
- Part (d): does a point estimate escape the limit? If we report a single number instead of an interval, can we do better?

**Theorem 4.1.**

**(a)** Let $g_a, g_b$ be admissible, $\Delta = | \theta(g_a) - \theta(g_b) |$, and $\omega_n = 1 - \| Q_a - Q_b \|_{\mathrm{TV}}$. If a procedure is valid at level $1 - \delta_a$ under $g_a$ and $1 - \delta_b$ under $g_b$, then for $s \in \{a, b\}$

$$Q_s\{\operatorname{diam} I_n \geq \Delta\} \ \geq \ [\omega_n - \delta_a - \delta_b]_+. \qquad (4.3)$$

**(b)** Let $P_X$ be atomless and $D_n = \{(X_i, g(X_i))\}_{i \leq n}$ with $X_i$ i.i.d. from $P_X$, where $g \in \{g_a, g_b\}$ is the true function. Suppose the class contains $g_a$ with $\theta(g_a) = 0$ and, for a set $R$ with $P_X(R) = p \in (0, 1)$, a function $g_b$ equal to $g_a$ off $R$ with $g_b \leq 0$ on $R$. Then $\omega_n = (1 - p)^n$ and $\Delta = p$, and a procedure valid at level $1 - \delta$ under both satisfies

$$Q_s\{\operatorname{diam} I_n \geq p\} \ \geq \ [(1 - p)^n - 2\delta]_+. \qquad (4.4)$$

If moreover $Q_{g_a}\{\operatorname{diam} I_n < p\} \geq 1 - \gamma$ with $2\delta + \gamma < 1$, then

$$n \ \geq \ \frac{\ln\{1/(2\delta+\gamma)\}}{\ln\{1/(1-p)\}} \ \geq \ (1 - p) \, \frac{\ln\{1/(2\delta+\gamma)\}}{p}. \qquad (4.5)$$

**(c)** Let $g_0$ have $\theta(g_0) = p_0$, let $P_X$ be atomless, and let $\tau \in (0, 1)$. Suppose the class contains functions $g_j^+ (j \leq K_+)$ and $g_j^- (j \leq K_-)$, all fixed before the experiment, such that

- $g_j^+$ equals $g_0$ except on a cell $R_j^+ \subseteq \{g_0 > 0\}$ of $P_X$-mass $\tau$, on which $g_j^+ \leq 0$;
- $g_j^-$ equals $g_0$ except on a cell $R_j^- \subseteq \{g_0 \leq 0\}$ of $P_X$-mass $\tau$, on which $g_j^- > 0$;
- the $K = K_+ + K_-$ cells are pairwise disjoint, and $K \geq 1$.

If a procedure, adaptive or not, is valid at level $1 - \delta_0$ under $g_0$ and under every $g_j^+$ and $g_j^-$, then

$$Q_{g_0}\{\operatorname{diam} I_n \geq \tau\} \ \geq \ 1 - \frac{n}{K} - 2\delta_0. \qquad (4.6)$$

Hence, if $2\delta_0 + \gamma < 1$and $\operatorname{diam} I_n < \tau$ with probability at least $1 - \gamma$ under $g_0$,

$$n \ \geq \ K \, (1 - 2\delta_0 - \gamma). \qquad (4.7)$$

For one-sided certification suppose $\delta_0 + \gamma < 1$. An upper limit $\bar{\theta}_n$ valid under every $g_j^+$ with $Q_{g_0}\{\bar{\theta}_n < p_0 + \tau\} \geq 1 - \gamma$ requires $n \geq K_+(1 - \delta_0 - \gamma)$. A lower limit $\underline{\theta}_n$ valid under every $g_j^-$ with $Q_{g_0}\{\underline{\theta}_n > p_0 - \tau\} \geq 1 - \gamma$ requires $n \geq K_-(1 - \delta_0 - \gamma)$. A bound is vacuous when the relevant count is zero.

When the cells may lie anywhere in the input space, atomlessness allows $K_+ = \lfloor (1 - p_0)/\tau \rfloor$ and $K_- = \lfloor p_0/\tau \rfloor$, so $K > 1/\tau - 2$ and

$$n \ \geq \ (\frac{1}{\tau} - 2)(1 - 2\delta_0 - \gamma),$$

$$n \ \geq \ \lfloor \frac{1-p_0}{\tau} \rfloor (1 - \delta_0 - \gamma) \ \text{ (upper)}, \qquad (4.8)$$

$$n \ \geq \ \lfloor \frac{p_0}{\tau} \rfloor (1 - \delta_0 - \gamma) \ \text{ (lower)}.$$

If the cells are confined to a region $\Omega' \subseteq \mathcal{X}$ of mass $m' = P_X(\Omega')$, replace $K_\pm$ by $K'_+ = \lfloor P_X(\{g_0 > 0\} \cap \Omega')/\tau \rfloor$ and $K'_- = \lfloor P_X(\{g_0 \leq 0\} \cap \Omega')/\tau \rfloor$, and $K$ by $K' = K'_+ + K'_- > m'/\tau - 2$; the bounds above then hold with these counts. All these bounds hold even if validity is required only on the finite family $\{g_0, g_j^\pm\}$.

**(d)** For any estimator $T(D_n)$,

$$\sup_{g \in \{ga, gb\}} E_g |T(Dn) - \theta(g)| \geq \frac{\Delta}{2} \omega n,$$

and in the setting of (b), where $\Delta = p$ and $\omega_n = (1 - p)^n$, the right-hand side equals $(p/2)(1 - p)^n$.

The lower bounds assume the class contains the exact sign-flip alternatives; in continuous classes the same bounds hold with $p$and $\tau$replaced by $p - \iota$ and $\tau - \iota$ via locally supported perturbations. Proofs of (a)–(d) are in Appendix.

In short, the answers of the questions are as follows: (a) If two possible true performance functions produce almost the same data, any valid interval must be wide enough to cover both. (b) With random sampling, we need roughly $1/p$ evaluations to certify a failure probability of size $p$. For example, certifying $p = 10^{-6}$ takes about a million runs. (c) Smarter sampling does not remove this cost for every problem in the class, so about $1/\tau$ evaluations are still needed to reach a bracket of width $\tau$, unless extra knowledge about the model rules out the hidden failure regions. (d) Reporting a single number instead of an interval does not help, because the same limit applies to point estimates.

Theorem 4.1 exposes why classical reliability theory is incomplete for a black-box performance function. Conventional methods — Monte Carlo, FORM/SORM, importance sampling, subset simulation, line sampling, surrogate-based approaches — return a point estimate of $P_f$ together with a confidence interval for sampling noise under the adopted model. That interval says nothing about whether the reported value represents the true function. The same finite evaluations may be compatible with admissible functions having substantially different failure probabilities, and Theorem 4.1 quantifies this non-identifiability and the evaluations needed to resolve it. An apparently precise estimate can therefore be seriously misleading. This is not a defect of any method — their statistical guarantees remain valid under their stated assumptions — but sampling confidence is not a structural guarantee for an unrestricted black box. A confidence interval for sampling error cannot supply the missing information, because the ambiguity lies in the model, not in the sample; classical reliability analysis does not produce the separate, non-statistical input that would.

The theorem is information-theoretic, not specific to any algorithm. It applies to fixed, adaptive and randomized procedures whenever their guarantees must hold over an admissible class containing sufficiently many indistinguishable alternatives. Without structural information excluding these — a pointwise certificate, a validated error bound, or an equivalent restriction of the class — no algorithm can guarantee an arbitrarily narrow interval from too few evaluations, however efficient its sampling. Sampling efficiency reduces the cost of exploration; structural information restricts which true functions remain compatible with the evidence. The two are not interchangeable. The oracle model counts evaluations of $g$; methods using gradients, Hessians or other solver information are covered when these are included in the transcript and the alternatives remain indistinguishable under the augmented information.

**Remark 4.1.** The two results of Theorem 2.1 and Theorem 4.1 are companions, not nested. Theorem 2.1 constructs the competing functions after the data are seen and carries no rate. Theorem 4.1 fixes the pair beforehand and quantifies how often their datasets are indistinguishable. As $\delta \to 0$, part (b) gives a wide interval with probability at least $(1 - p)^n$, not with probability one, so it does not recover Theorem 2.1. Their common message is that finite observations cannot exclude unsampled failure regions, unless validated knowledge restricts the class or the sampling price of order $1/p$ is paid.

**Remark 4.2.** Following Theorem 4.1, knowing only that the performance function is smooth, or that its derivatives are bounded, does not protect against a hidden failure region: a function that is small everywhere satisfies any such bound and can change sign inside an unsampled region. A bound becomes useful once it is combined with evaluations whose values are large compared with it. A Lipschitz bound $L$ and an evaluation $y > 0$ at $x_0$ certify the whole ball of radius $y/L$ about $x_0$ as safe, and a derivative bound with an exact Taylor expansion at a design point certifies a neighbourhood of it (Section 5). The price is coverage; the certified regions must cover most of the probability mass, and the number of evaluations needed grows quickly with the dimension.

Choose a unit vector $u$ for which $u^\top X$ has no atoms; almost every direction works when $P_X$ is atomless. Indeed, for independent copies $X, X'$ and a uniform direction $U$, the set $\{u: u^\top(x - x') = 0\}$ has spherical measure zero for each $x \neq x'$, so $P(U^\top X = U^\top X') = 0$ by Fubini. Choose $t$ with $P_X(u^\top X < t) = p$ and put $s = u^\top x - t$. Then $g_a = |\tanh s|$ and $g_b = \tanh s$ are bounded, continuous and 1-Lipschitz; $g_a > 0$ almost surely, $g_b \leq 0$ on $\{s < 0\}$, and they coincide elsewhere. A $C^\infty$ pair with all derivatives bounded is $g_a = e^{-1/s^2}$, $g_b = \mathrm{sgn}(s)e^{-1/s^2}$, both set to $0$ at $s = 0$. Multiplying both functions by a sufficiently small positive constant preserves their failure probabilities while satisfying any prescribed finite collection of positive upper bounds on their magnitude and derivatives. Thus finite-order smoothness and finite derivative bounds alone do not exclude such alternatives. Real-analytic functions that agree on a nonempty open set of a connected open domain agree everywhere, so analyticity excludes this particular locally modified pair; it does not, by itself, imply that finitely many evaluations identify an arbitrary analytic function or its failure probability.

**Remark 4.3.** A valid pointwise certificate excludes sign changes on $\{g_n \leq -B\}$ and $\{g_n > B\}$, so competing functions can differ only inside the ambiguity region $A = \{-B < g_n \leq B\}$. There the resolution limit remains active. If the ambiguity region and the disjoint alternative cells are fixed before the experiment (or the argument is made conditionally on the information used to construct them), and the alternatives remain admissible under the certificate ($|g - g_n| \leq B$ inside $A$), part (c) gives the lower-bound scale $\Omega(M_A/\tau)$ evaluations for detecting a localised failure contribution of mass $\tau$ inside $A$. This is a worst-case statement over classes containing such alternatives, not a claim that every problem with ambiguity mass $M_A$ needs $M_A/\tau$ evaluations.

## 4.2 Reliability brackets from coverage

This subsection provides the general transfer theorem (Theorem 4.2) that converts a coverage premise into a reliability bracket. The next two subsections supply that premise in two ways, scenario optimisation (Section 4.3) and split-conformal prediction (Section 4.4), and Section 4.5 gives a bracket that bypasses the coverage premise altogether.

Let $D$ be the random dataset (training and calibration data) from which $I_D$ is built, and let $X$ be independent of $D$. The endpoints $(x, D) \mapsto L_D(x), U_D(x)$ are jointly measurable. The conditional miscoverage of the realized predictor is

$$\eta(D) = P_X\{g^*(X) \notin I_D(X) \mid D\}. \tag{4.9}$$

When the interval is the certificate interval $I_D(x) = [g_n, (x) - B(x)g_n(x) + B(x)]$, the certificate states $P_X(g^*(X) \notin I_D(X) \mid D) = 0$, so the premise of Theorem 4.2 holds with $\epsilon = 0$ for every $D$. The bracket (4.10) then reduces to the deterministic one of Theorem 3.1, $P_c \leq P_f \leq P_c + M_A$, with no clipping needed.

**Theorem 4.2.** Suppose $P_D\{\eta(D) \le \epsilon\} \ge 1 - \delta$. Then, with probability at least $1 - \delta$ over $D$,

$$\max\{0,\, P_c(D) - \epsilon\} \;\le\; P_f \;\le\; \min\{1,\, P_c(D) + M_A(D) + \epsilon\}. \qquad (4.10)$$

Before clipping, the width is $M_A(D) + 2\epsilon$.

Proof is presented in Appendix.

The guarantee has two probability levels: $1 - \epsilon$ is the population coverage required of the realized predictor, and $1 - \delta$ is the confidence over repeated datasets that it is achieved. No claim is made that every realized dataset yields a predictor with miscoverage at most $\epsilon$.

**Remark 4.4.** Define

$$e^- = P_X(U_D \le 0, g^*(X) > 0),\; e^+ = P_X(L_D > 0, g^*(X) \le 0),\; q = P_X(A_D,\, g^*(X) \le 0).$$

The first two events are disjoint subsets of $C_D^c$, so $e^- + e^+ \le \eta$. Splitting $\{g^*(X) \le 0\}$ over the three regions gives

$$P_f = P_c - e^- + q + e^+,\; 0 \le q \le M_A. \qquad (4.11)$$

Equivalently, when the stratum masses are positive and with $r_- = P_X(g^*(X) > 0 \mid S^-)$, $r_A = P_X(g^*(X) \le 0 \mid A)$, $r_+ = P_X(g^*(X) \le 0 \mid S^+)$,

$$P_f = P_c(1 - r_-) + M_A\, r_A + w_+\, r_+.$$

Here, only uncovered inputs classified as failed or safe create an error; uncovered inputs inside $A$ are already counted at full mass in $M_A$. The lower end depends only on $e^-$ and the upper end only on $e^+$. If these can be bounded separately, $e^{\pm} \le \bar{e}^{\pm}$ (for the realized $D$ or on a stated confidence event), the bracket sharpens to $[\max\{0, P_c - \bar{e}^-\}, \min\{1, P_c + M_A + \bar{e}^+\}]$, of width at most $M_A + \bar{e}^- + \bar{e}^+$. Section 4.5 bounds $r_-, r_A, r_+$ by direct sampling instead of by a coverage premise.

**Corollary 4.1.** If $E_D[\eta(D)] \le \alpha$, where the expectation is over the full randomness of the dataset, then

$$\max\{0,\, E_D[P_c] - \alpha\} \;\le\; P_f \;\le\; \min\{1,\, E_D[P_u] + \alpha\}. \qquad (4.12)$$

Proof is given in Appendix.

This is a statement over repeated datasets, not a statement about the interval computed from the realized $D$. Markov's inequality, $P\{\eta > \alpha/\delta\} \le \delta$, converts an expectation bound into the premise of Theorem 4.2 with $\epsilon = \min\{1, \alpha/\delta\}$; this is valid but usually too conservative.

**Corollary 4.2.** In practice $P_c(D)$ and $P_u(D)$ are computed by Monte Carlo on inputs alone, with no evaluation of $g^*$. Let $X_1^{MC}, \ldots, X_{N_{MC}}^{MC}$ be i.i.d. from $P_X$ and independent of $D$, and let

$$C_c = \sum_{t=1}^{N_{MC}} \mathbb{1}\{U_D(X_t^{MC}) \le 0\},\; C_u = \sum_{t=1}^{N_{MC}} \mathbb{1}\{L_D(X_t^{MC}) \le 0\}$$

be the numbers of Monte Carlo inputs classified as failed ($U_D \le 0$, the certainly-failed region) and as failed-or-ambiguous ($L_D \le 0$, the certainly-failed region together with the ambiguity region). Their sample fractions $C_c/N_{MC}$ and $C_u/N_{MC}$ estimate $P_c(D)$ and $P_u(D)$, respectively. Let $\ell_{CP}(C, N, \delta_{MC}/2)$ and $u_{CP}(C, N, \delta_{MC}/2)$ denote the exact one-sided Clopper–Pearson lower and upper [61], each at tail $\delta_{MC}/2$, for $C$ successes in $N$ trials. If the premise of Theorem 4.2 holds, then, with probability at least $1 - \delta - \delta_{MC}$ jointly over $D$and the Monte Carlo sample,

$$P_f \in [\max\{0,\, \ell_{CP}(C_c, N_{MC}, \delta_{MC}/2) - \epsilon\},\, \min\{1,\, u_{CP}(C_u, N_{MC}, \delta_{MC}/2) + \epsilon\}]. \qquad (4.13)$$

The proof is in Appendix.

In the following subsections, we study some approaches for obtaining reliability brackets with probabilistic certificate, under explicit assumptions on the stipulated input distribution, sampling design, and, where relevant, predictor construction or optimization.

## 4.3 Scenario certification

Scenario optimization provides a population-coverage guarantee for an interval predictor. The scenario theory is due to [62] [63] [64], the interval-predictor formulation to [65]; only the components needed for the transfer in Theorem 4.2 are stated here.

The idea of this approach is to fit an interval predictor within a convex family so that it contains every observed response. The scenario theorem then bounds, with high confidence, the probability that a new response falls outside the fitted interval.

Let $D_N = \{(X_i, Y_i)\}_{i=1}^{N}$, where $Y_i = g^\star(X_i)$ and $X_i$ are i.i.d. from $P_X$. For a prescribed convex family $I_\xi(x) = \left[L_\xi(x), U_\xi(x)\right]$, solve

$$
\begin{aligned}
\min_{\xi \in \Xi} \quad & c(\xi) \\
\text{subject to} \quad & L_\xi(X_i) \leq Y_i \leq U_\xi(X_i), \qquad i = 1, \ldots, N.
\end{aligned}
\tag{4.14}
$$

The scenario guarantee requires the following conditions. The set $\Xi$ is closed and convex, and $c$ is proper, convex and lower-semicontinuous. For every $(x, y)$,

$$
h_\xi(x, y) = \max\{L_\xi(x) - y,\ y - U_\xi(x)\}
$$

is convex in $\xi$; this holds, for example, when $L_\xi$ is convex and $U_\xi$ is concave in $\xi$, including affine endpoint parameterisations. The ordering $L_\xi(x) \leq U_\xi(x)$ must hold throughout $\mathcal{X}$, not merely at the sampled inputs. The objective, parameterisation and hyperparameters are fixed before sampling, and the constraints are enforced exactly as in (4.14).

Let $\xi_N$ denote the selected solution, and let $\zeta$, with $1 \leq \zeta \leq N$, be a valid a priori upper bound on its support dimension. The exact scenario bound of [64] gives, for every $\epsilon \in (0,1)$,

$$
P_{D_N}\{\eta(D_N) > \epsilon\} \leq \sum_{j=0}^{\zeta-1} \binom{N}{j} \epsilon^j (1-\epsilon)^{N-j}, \qquad \eta(D_N) = P_X\{g^\star(X) \notin I_{\xi_N}(X) \mid D_N\}. \tag{4.15}
$$

Choose $\epsilon_{sc}$ so that the right-hand side is at most $\delta_{sc}$. Theorem 4.2 then gives a reliability bracket with confidence at least $1 - \delta_{sc}$, and Corollary 4.2 gives the computable bracket with confidence at least $1 - \delta_{sc} - \delta_{MC}$, accounting for Monte Carlo estimation of its endpoints. Before clipping, its width is $M_A + 2\epsilon_{sc}$. Thus a target width $\tau$ requires $M_A + 2\epsilon_{sc} \leq \tau$, in particular $M_A < \tau$. Inverting the scenario bound gives the sufficient sample-size order $N = O\left(\frac{\zeta + \ln(1/\delta_{sc})}{\tau - M_A}\right)$, for fixed confidence, with constants depending on the scenario bound.

The scenario approach is not a variance-reduction method; the same true-function evaluations used to fit the predictor could instead be used directly for Monte Carlo estimation. Its benefit is a reusable interval predictor (e.g., using in reliability-based design optimization) with controlled population coverage.

## 4.4 Split-conformal certification

Split-conformal prediction provides marginal coverage under exchangeability, without requiring a convex optimization problem, but it needs an additional independent calibration set [43], [44], [66] , [66]. The conformal construction for reliability analysis developed in [46], satisfying a marginal coverage guarantee which produces a corresponding expectation-level certified interval.

Let $D_{\mathrm{tr}}$ be the proper training data and let $D_{\mathrm{cal}} = \{(X_i, Y_i)\}_{i=1}^{n_{\mathrm{cal}}}$ be an independent calibration set. The predictor and score are fixed without using the calibration data. For a point predictor $g_n$, use scores $S_i = |g_n(X_i) - Y_i|$; for a raw ordered interval $[L_{\mathrm{raw}}, U_{\mathrm{raw}}]$, use

$$S_i = \max\{0,\ L_{\mathrm{raw}}(X_i) - Y_i,\ Y_i - U_{\mathrm{raw}}(X_i)\}.$$

Set $k$ to be the smallest integer greater than or equal to $(n_{\mathrm{cal}} + 1)(1 - \alpha)$, and let $\hat{q}$ be the $k$-th smallest calibration score, with $\hat{q} = +\infty$ if $k > n_{\mathrm{cal}}$. The calibrated interval is $[g_n - \hat{q}, g_n + \hat{q}]$ for a point predictor, or $[L_{\mathrm{raw}} - \hat{q}, U_{\mathrm{raw}} + \hat{q}]$ for a raw interval.

A finite $\hat{q}$ requires $n_{\mathrm{cal}} \geq 1/\alpha - 1$. Under exchangeability of the calibration and test observations,

$$P\{g^{\star}(X) \in I_{\alpha}(X)\} \geq 1 - \alpha, \quad (4.16)$$

jointly over the calibration set and the test input.

For a high-confidence reliability bracket, the marginal guarantee must be converted into a bound on the realized predictor’s miscoverage. Suppose that, conditional on $D_{\mathrm{tr}}$, the calibration scores and the test score are i.i.d. with distribution function $F$. This additional i.i.d. condition is needed for the following conversion; exchangeability alone does not suffice. By the probability integral transform, $F(\hat{q})$ stochastically dominates the $k$-th order statistic of $n_{\mathrm{cal}}$ independent uniform variables. Consequently,

$$\eta(D) \mid D_{\mathrm{tr}} \preccurlyeq_{\mathrm{st}} \mathrm{Beta}(n_{\mathrm{cal}} + 1 - k, k), \qquad \eta(D) = 1 - F(\hat{q}), \quad (4.17)$$

where $\preceq_{\mathrm{st}}$ denotes stochastic dominance, i.e.

$$P\,(\eta(D) \leq t \mid D_{\mathrm{tr}}) \ \geq \ P\,(\mathrm{Beta}(n_{\mathrm{cal}} + 1 - k,\ k) \leq t) \text{ for all } t,$$

with equality in law when $F$ is continuous. Atoms in the score distribution make the bound conservative. Let $\epsilon_{\mathrm{conf}}$ be the $(1 - \delta_{\mathrm{conf}})$-quantile of this Beta distribution. Then

$$P_D\{\eta(D) \leq \epsilon_{\mathrm{conf}}\} \geq 1 - \delta_{\mathrm{conf}},$$

and Theorem 4.2 gives the reliability bracket

$$\max\{0, P_c - \epsilon_{\mathrm{conf}}\} \leq P_f \leq \min\{1, P_c + M_A + \epsilon_{\mathrm{conf}}\}$$

with confidence at least $1 - \delta_{\mathrm{conf}}$. For its computable form, let $X_1^{MC}, \ldots, X_{N_{MC}}^{MC}$ be i.i.d. from $P_X$, drawn independently of the training and calibration data, and define the counts

$$C_c = \sum_{t=1}^{N_{MC}} \mathbf{1}\,\{U_D(X_t^{MC}) \leq 0\},\ C_u = \sum_{t=1}^{N_{MC}} \mathbf{1}\,\{L_D(X_t^{MC}) \leq 0\},$$

that is, $C_c$ and $C_u$ are the numbers of Monte Carlo inputs classified as certainly failed $(U_D \leq 0)$ and as failed-or-ambiguous $(L_D \leq 0)$, respectively. Then, with probability at least $1 - \delta_{\mathrm{conf}} - \delta_{MC}$,

$$P_f \in [\max\{0, \ell_{CP}(C_c, N_{MC}; \delta_{MC}/2) - \epsilon_{\mathrm{conf}}\},\ \min\{1, u_{CP}(C_u, N_{MC}; \delta_{MC}/2) + \epsilon_{\mathrm{conf}}\}] \quad (4.18)$$

where $\ell_{CP}$ and $u_{CP}$ are the exact one-sided Clopper–Pearson limits [61].

## 4.5 Direct stratified Monte Carlo validation

This subsection develops a finite-sample reliability bracket for a black-box performance function. It is based on direct evaluations of the true performance function within a partition defined by a surrogate or an interval predictor. A preliminary predictor partitions the input space into predicted-failure, ambiguous, and predicted-safe regions. Stratified sampling then allocates direct evaluations of the true performance function across these regions, allowing their conditional failure rates to be bounded separately and combined into a finite-sample reliability interval. The validity of the resulting interval does not depend on the accuracy of the predictor.

Conditional on preliminary data $D$, let $[L_D, U_D]$ be a measurable interval predictor with $L_D \leq U_D$, and define

$$S^- = \{x: U_D(x) \leq 0\},\ A = \{x: L_D(x) \leq 0 < U_D(x)\},\ S^+ = \{x: L_D(x) > 0\}.$$

These sets partition the input space. They are predicted-failure, ambiguous, and predicted-safe regions, respectively; the predictor is unvalidated, so no region is assumed to have a known failure status. Unlike Section 3.5, where the failure status outside the ambiguity region is established by a valid pointwise certificate, every region here is validated by fresh sampling.

Because the predictor is unvalidated, the failure status of each stratum is unknown, but the partition still reduces the failure probability to a weighted sum of three conditional rates.

Let $w_k = P_X(S^k)$ and define

$$
\begin{aligned}
r_- &= P_X(g^*(X) > 0 \mid X \in S^-), \\
r_A &= P_X(g^*(X) \le 0 \mid X \in A), \\
r_+ &= P_X(g^*(X) \le 0 \mid X \in S^+).
\end{aligned}
$$

Then

$$P_f = w_-(1 - r_-) + w_A r_A + w_+ r_+. \tag{4.19}$$

The identity is exact for any predictor: it assumes nothing about the accuracy of $S^-$, $A$, or $S^+$, and no rate is assumed known or zero. Its role is to isolate what must be estimated. Each term is the probability mass of a stratum multiplied by a conditional rate that can be estimated by sampling inside that stratum alone, so the three-dimensional reliability problem is reduced to three one-dimensional binomial estimation problems. The sampling design below fixes those estimates in advance, and the Clopper–Pearson limits then convert them into a bracket on $P_f$.

The decomposition (4.19) leaves only the three conditional rates to be estimated. Because each rate is conditional on a stratum, it can be estimated by sampling inside that stratum alone, and the sample sizes can be fixed before any validation outcome is seen. Conditional on $D$, fix the sample sizes $n_-, n_A, n_+$ before observing validation outcomes. Using fresh sampling randomness independent of $D$, draw independent samples from $P_X(\cdot \mid S^k)$ in each positive-mass stratum. Evaluate $g^*$, and let $F_k$ denote the corresponding error or failure counts. Then, conditional on $D$,

$$F_k \sim \text{Bin}(n_k, r_k), \; k \in \{-, A, +\},$$

which is what licenses the exact Clopper–Pearson limits of Theorem 4.4. The union-bound coverage argument does not require independence between the three counts; independent sampling across strata is a natural design. The validation samples must be fresh holdout evaluations; reusing predictor-training observations generally invalidates this binomial premise unless a separate dependence-aware guarantee is established. Conditional sampling can itself be costly for rare strata: rejection sampling requires about $1/w_k$ proposals per accepted sample, and any sampler producing independent conditional draws is admissible.

Let $\ell_{n,a}(F)$ and $u_{n,a}(F)$ denote the one-sided Clopper–Pearson lower and upper limits, respectively, with tail probability $a$.

**Theorem 4.4.** Define $u_-, \ell_A, u_A, u_+$ using tail probability $\delta_v/4$. Then

$$w_-(1 - u_-) + w_A \ell_A \le P_f \le w_- + w_A u_A + w_+ u_+. \tag{4.20}$$

The bracket covers $P_f$ with probability at least $1 - \delta_v$ over the validation randomness, conditional on $D$.

The result follows by combining the four one-sided Clopper–Pearson guarantees with the union bound. The bracket is conservative, and its limiting width is $w_- r_- + w_+ r_+$; it therefore does not vanish whenever the predictor misclassifies positive mass in either outer stratum.

Alternatively, construct all six one-sided limits using tail probability $\delta_v/6$. The resulting bracket is

$$
\begin{aligned}
& w_-\left(1 - u_-^{(6)}\right) + w_A \ell_A^{(6)} + w_+ \ell_+^{(6)} \\
& \quad \le P_f \le w_-\left(1 - \ell_-^{(6)}\right) + w_A u_A^{(6)} + w_+ u_+^{(6)}.
\end{aligned}
\tag{4.21}
$$

It has coverage at least $1 - \delta_v$, conditional on $D$, by the union bound over the six one-sided limits, and its width converges to zero as all three sample sizes increase, regardless of classification errors. It need not be wider than the four-limit bracket: the lower limits on $r_-$ and $r_+$ can tighten its upper and lower endpoints, respectively.

The six-limit width (4.21) depends on the sample sizes $n_k$, so, once a total budget $N = \sum_k n_k$ is fixed, the design question becomes how to divide it among the three strata. For sufficiently large sample sizes the width is approximately

$$W_6 \approx 2z_{1-\delta_v/6} \sum_{k \in \{-,A,+\}} \frac{w_k \sqrt{r_k(1-r_k)}}{\sqrt{n_k}},$$

so minimizing this approximation subject to $\sum_k n_k = N$ gives $n_k \propto \left[ w_k \sqrt{r_k(1-r_k)} \right]^{2/3}$.

This is an approximate allocation for minimizing bracket width, not a finite-sample optimality result. In practice, estimate the rates using an independent pilot, fix the validation sample sizes, and then collect fresh validation data; the Clopper–Pearson coverage guarantee is preserved conditional on the pilot. Adapting sample sizes or stopping based on the same validation outcomes requires a time-uniform or otherwise calibrated procedure.

The distinctive feature of this construction is the use of a predictor-defined partition to organize direct validation of a black-box performance function. It allocates evaluations across predicted-failure, ambiguous, and predicted-safe regions, providing separate finite-sample bounds on the outer-region classification errors and the conditional failure rate inside the ambiguous region. This gives an interpretable regional decomposition of reliability and allows the evaluation budget to be allocated deliberately. The validity of the resulting bracket does not depend on predictor accuracy or coverage. However, the method does not guarantee a narrower bracket or greater efficiency than crude Monte Carlo.

The approaches presented in this section provide complementary routes to probabilistic reliability guarantees. Scenario optimization and split-conformal prediction construct interval predictors with controlled population coverage, whereas direct stratified Monte Carlo validation obtains a reliability bracket through fresh evaluations of the true performance function without requiring predictor coverage. These guarantees are not free: when no validated structural information is available, probabilistic certification requires an explicit sampling or coverage premise, together with the associated computational cost.

For a single fixed reliability problem, crude Monte Carlo with an exact binomial confidence interval remains a valid alternative, and the approaches presented here are not claimed to outperform it in evaluation efficiency or bracket width. The additional value of interval-predictor methods is their potential reuse in subsequent analyses, including repeated reliability assessments and reliability-based design optimization, provided their coverage guarantees remain valid for the relevant input distributions. When formal certification is not required, surrogate-based estimates and empirically informed bounds may still be useful in practice (see [46], [67]), but they must be distinguished from guaranteed reliability statements.

## 5. Certifying FORM and SORM

This section validates the theoretical results of Sections 2 and 3 by explicitly constructing deterministic certificates and examining the resulting intervals. This exercise also opens a new perspective on FORM and SORM, shifting the focus from asymptotic approximation to a rigorous information-based view. We analyze problems in which the true performance functions are known in closed form; consequently, all required quantities—the design point $x^*$, the gradient $a$, the Hessian $H$, and the related derivative bounds can be computed exactly or to high precision. We derive explicit formulas of $B$ for FORM and SORM. Results demonstrate how the certified interval $[P_c, P_c + M_{\mathcal{A}}]$ behaves as the approximation quality varies, and how the ambiguity mass $M_A$ serves as a diagnostic of the reliability of the classical FORM/SORM estimates.

Let $X \sim \mathcal{N}(0, I_d)$ and let $g^*: \mathbb{R}^d \to \mathbb{R}$ be the true performance function, assumed twice continuously differentiable in a neighbourhood of the design point. Define

$$x^* = \arg\min_{g^*(x)=0} \| x \|,$$

$$\beta = \| x^* \|,$$

$$a = \nabla g^*(x^*),$$

$$H = \nabla^2 g^*(x^*).$$

Because $g^*(x^*) = 0$, the constant term in the Taylor expansions vanishes. The first- and second-order approximations at $x^*$ are

$$\tilde{g}_{\text{FORM}}(x) = a^{\mathsf{T}}(x - x^*), \tag{5.1a}$$

$$\tilde{g}_{\text{SORM}}(x) = a^{\mathsf{T}}(x - x^*) + \tfrac{1}{2}(x - x^*)^{\mathsf{T}} H (x - x^*). \tag{5.1b}$$

Let $D_R = \{x: \| x \| \leq R\}$ be a compact ball with tail probability $\varepsilon_{\text{tail}}$ (for $d = 2$, $\varepsilon_{\text{tail}} = e^{-R^2/2}$ and in general $\varepsilon_{\text{tail}} \leq \exp\left\{-\left(R - \sqrt{d}\right)^2/2\right\}$ for $R \geq \sqrt{d}$).

## 5.1. Certified FORM

We assume $\sup_{x \in D_R} \| \nabla^2 g^*(x) \|_{\text{op}} \leq L_2 < \infty$ (operator norm of the Hessian). By Taylor’s theorem with Lagrange remainder, for any $x \in D_R$ there exists $\xi$ on the segment $[x, x^*] \subset D_R$ such that

$$g^*(x) - \tilde{g}_{\text{FORM}}(x) = \frac{1}{2}(x - x^*)^{\mathsf{T}} \nabla^2 g^*(\xi)\,(x - x^*).$$

Taking absolute values and using the operator norm bound gives

$$| g^*(x) - \tilde{g}_{\text{FORM}}(x) | \leq \frac{L_2}{2} \| x - x^* \|^2 \tag{5.2}$$

which is the deterministic certificate of FORM, with

$$B_{\text{FORM}}(x) = \frac{L_2}{2} \| x - x^* \|^2.$$

Here, $L_2$ is the supremum of the Hessian operator norm $L_2 = \sup\limits_{x \in D_R} \| \nabla^2 g^*(x) \|_{\text{op}}$, which controls the second-order (quadratic) remainder of the Taylor expansion.

## 5.2. Certified SORM

Assume that $\sup_{x \in D_R} \max_{\|v\|=1} | D^3 g^*(x)[v, v, v] | \leq L_3 < \infty$. The Lagrange remainder of the quadratic Taylor expansion yields, for some $\xi$ on $[x, x^*]$,

$$g^*(x) - \tilde{g}_{\text{SORM}}(x) = \frac{1}{6} D^3 g^*(\xi)[x - x^*, x - x^*, x - x^*].$$

Since $| D^3 g^*(\xi)[h, h, h] | \leq L_3 \| h \|^3$ by the definition of $L_3$,

$$| g^*(x) - \tilde{g}_{\text{SORM}}(x) | \leq \tfrac{L_3}{6} \| x - x^* \|^3. \tag{5.3}$$

Therefore, (5.3) is determistic certificate of SORM with

$$B_{\text{SORM}}(x) = \tfrac{L_3}{6} \| x - x^* \|^3,$$

in which $L_3$ is the supremum of the third-order directional derivative $L_3 = \sup_{x \in D_R} \max_{\|v\|=1} | D^3 g^*(x)[v, v, v] |$, that controls the third-order (cubic) remainder of the Taylor expansion.

## 5.3. Certified intervals

By Theorem 3.1, for any approximation $\tilde{g}$ and any valid certificate $B$ satisfying $| \tilde{g}(x) - g^*(x) | \leq B(x)$ for all $x$, the true failure probability satisfies

$$P_f \in [\, P_c,\, P_c + M_A + \varepsilon_{\text{tail}} \,], \qquad (5.4)$$

where

$$P_c = \mathbb{P}(\tilde{g}(X) \leq -B(X),\, X \in D_R), M_A = \mathbb{P}(| \tilde{g}(X) | \leq B(X),\, X \in D_R). \qquad (5.5)$$

Both $P_c$ and $M_A$ are computed by Monte Carlo over the cheap approximation $\tilde{g}$ and the certificate $B$, requiring zero additional evaluations of $g^*$. The tail term $\varepsilon_{\text{tail}}$ accounts for the probability mass outside $D_R$.

Applying (5.4) with $\tilde{g} = \tilde{g}_{\text{FORM}}$ and $B = B_{\text{FORM}}$ from (5.2) yields the certified FORM interval; applying it with $\tilde{g} = \tilde{g}_{\text{SORM}}$ and $B = B_{\text{SORM}}$ from (5.3) yields the certified SORM interval. In both cases the certificate is valid, deterministic, and computable from the derivative bounds $L_2, L_3$ alone. It provides a guaranteed range that contains the true failure probability, with width $M_A$ quantifying the approximation uncertainty.

**Remark.** When a constant outer certificate is needed, one may take $M_{\text{global}} \leq \frac{L_2}{2}(2R)^2$ for FORM and $M_{\text{global}} \leq \frac{L_3}{6}(2R)^3$ for SORM, because the maximal distance within $D_R$ is $2R$. These bounds are finite and parameter-free.

## 5.4 Numerical validation

We validate the certified FORM and SORM intervals on three analytical performance functions of increasing nonlinearity. For each case, the true failure probability is obtained by MCS (reference). The derivative bounds $L_2, L_3$ are derived exactly over a compact ball $D_R$ with $R = 6.5$.

### 5.4.1. Linear function

Consider the linear performance function with two standard normal random variables:

$$g^*(x) = 9 - (x_1 + x_2).$$

The failure condition is $g^*(x) \leq 0$. Because the function is linear, the Hessian is zero everywhere, and the third derivatives are also zero. Hence the derivative bounds are $L_2 = 0$ and $L_3 = 0$. The design point is obtained by solving $\min \| x \|$ subject to $x_1 + x_2 = 9$. By symmetry, $x^* = (4.5,4.5)$ and the reliability index is $\beta = \| x^* \| = 4.5\sqrt{2} \approx 6.364$. The true failure probability can be computed exactly: since $x_1 + x_2 \sim \mathcal{N}(0,2)$, we have

$$P_f = \mathbb{P}(x_1 + x_2 \geq 9) = 1 - \Phi\left(\frac{9}{\sqrt{2}}\right) \approx 9.83 \times 10^{-11},$$

where $\Phi$ is the standard normal CDF.

For FORM, the linear approximation coincides exactly with the true function, so the certificate $B_{\text{FORM}}(x) = \frac{L_2}{2} \| x - x^* \|^2$ is identically zero. The same holds for SORM because the quadratic term vanishes. Therefore, the certified intervals collapse to a single point:

$$[P_c,\ P_c + M_A] = [9.83 \times 10^{-11},\ 9.83 \times 10^{-11}].$$

The ambiguity mass is zero, indicating that no epistemic uncertainty remains – the approximation is perfect. This case confirms that when the true function is linear, FORM (and SORM) are exactly certified, and the classical point estimate is guaranteed.

### 5.4.2. Weakly nonlinear quadratic function

Consider the quadratic performance function

$$g^*(x) = 6 - (x_1 + x_2) - 0.2\,(x_1^2 + x_2^2).$$

The function has a single design point obtained by symmetry: $x^* = (c, c)$ with $c \approx 2.110$ (see Figure 5), giving the reliability index $\beta = \| x^* \| \approx 2.984$. The failure probability estimated by Monte Carlo with $5 \times 10^6$ samples, is $P_f = 1.986 \times 10^{-3}$.

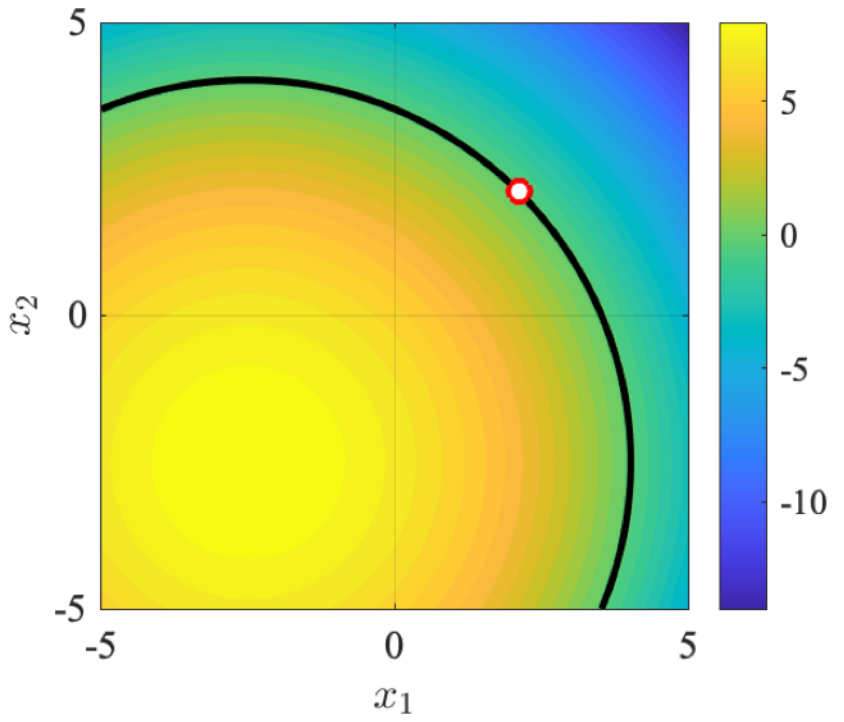

Figure 5. Performance function and design point for the quadratic example. The true limit-state surface is shown together with the design point $x^*$ (red dot).

The Hessian of $g^*$ is constant $\mathrm{diag}(-0.4, -0.4)$, with operator norm $0.4$, so $L_2 = 0.4$; all third derivatives vanish, so $L_3 = 0$.

Because $L_3 = 0$, the cubic remainder vanishes and $B_{\mathrm{SORM}}(x) \equiv 0$. The quadratic Taylor expansion is exact: $g_{\mathrm{SORM}} = g^*$ globally. Consequently, the exact probability of the SORM surrogate equals the true failure probability:

$$P(g_{\mathrm{SORM}}(X) \leq 0) = P_f = 1.986 \times 10^{-3}.$$

Since $B_{\mathrm{SORM}}(x) \equiv 0$, the certified SORM interval collapses to a single point:

$$[P_c, P_c + M_A] = [1.986 \times 10^{-3}, 1.986 \times 10^{-3}].$$

It is important to distinguish this from the classical Breitung SORM approximation, which evaluates the probability of the quadratic surrogate using an asymptotic curvature formula. Breitung's formula gives $P_{\mathrm{SORM}} = \Phi(-\beta)(1 + \beta\kappa)^{-1/2} \approx 1.934 \times 10^{-3}$ ($\beta \approx 2.98367$ and $\kappa \approx -0.1534$). The difference between Breitung's approach and the exact probability of the same surrogate—about $2.6\%$—is the asymptotic approximation error of Breitung's formula at finite $\beta$, not an error in the surrogate. This example illustrates that even when the computational model is exact, the probability formula applied to it may not be; the certified framework avoids this issue by computing the exact probability of the surrogate and certifying the surrogate itself.

The FORM approximation uses the certificate $B_{\mathrm{FORM}}(x) = \frac{L_2}{2} \| x - x^* \|^2 = 0.2\, \| x - x^* \|^2$. Numerical quadrature gives $P_c = 1.1566 \times 10^{-3}$ and $M_A = 8.2901 \times 10^{-4}$, so the certified FORM interval is $[P_c,\ P_c + M_A] = [1.1566 \times 10^{-3},\ 1.986 \times 10^{-3}]$.

The true failure probability coincides with the upper endpoint. Because the FORM certificate is tight for this problem — $| g^*(x) - g_{\mathrm{FORM}}(x) | = B_{\mathrm{FORM}}(x)$ holds with equality everywhere — the worst-case admissible function places all of the ambiguity mass on the failure side, giving $\theta_A = 1$ and $P_f = P_c + M_A$. The width $M_A = 8.2901 \times 10^{-4}$ therefore quantifies the full epistemic uncertainty introduced by neglecting the quadratic term. For comparison, the classical point estimates (uncertified, assuming $B \equiv 0$) are $\Phi(-\beta) = 1.4241 \times 10^{-3}$ for FORM and $1.934 \times 10^{-3}$ for the Breitung SORM formula — the former underestimating $P_f$ by about 28%, the latter by about 2.6%.

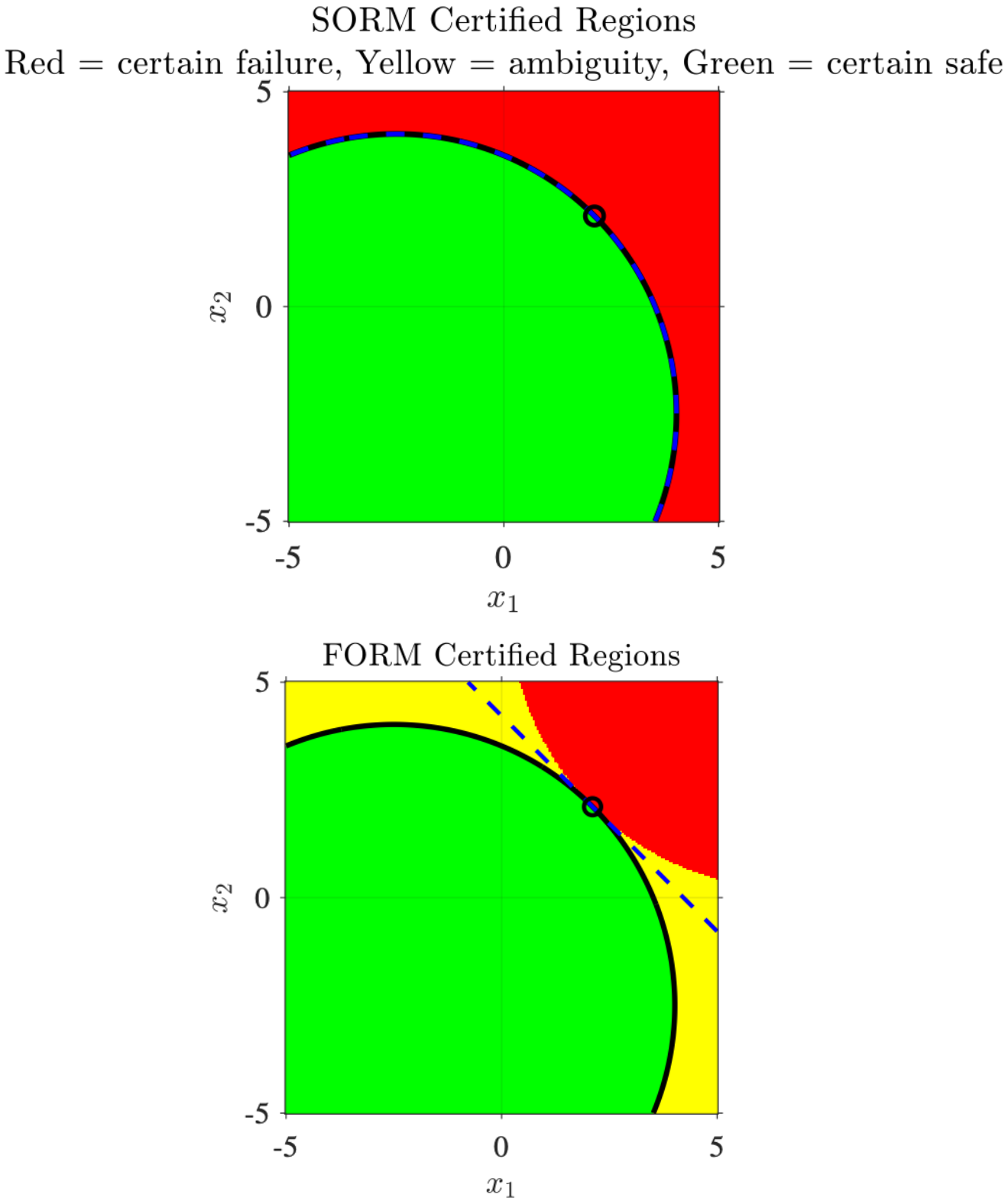

Figure 6. Certified reliability regions (certainly failed, ambiguous, certainly safe) for the FORM and SORM approximations of Quadratic function.

Figure 6 shows the certified and ambiguity regions for this example. The quadratic Taylor expansion is exact here, so $B_{\mathrm{SORM}} \equiv 0$ and no SORM ambiguity region appears. In contrast, the FORM approximation leaves a distinct yellow ambiguity band around the surrogate limit-state surface, reflecting the epistemic uncertainty due to the neglected quadratic term.

For this example, targeted sampling (see subsection 3.5 and Figure 4) applies to the FORM ambiguity region, since $L_3 = 0$ makes the SORM certificate identically zero. The certified quantities $P_c$ and $M_A$ remain fixed, so the deterministic interval $[P_c,\ P_c + M_A]$ does not change. As shown in Figure 7, after $N_A = 300$ true evaluations, the refined fraction converges to $\hat{\theta}_A = 1.0000$—matching the exact value $\theta_A^* = 1.0000$—and yields the refined estimate $\hat{P}_f^{\mathrm{ref}} = 1.986 \times 10^{-3}$, coinciding with the true $P_f$ to numerical precision. The high-probability interval at $\delta = 0.05$ shrinks from width $8.2901 \times 10^{-4}$ to $6.50 \times 10^{-5}$—a $12.8 \times$reduction at the standard Monte Carlo rate—and remains inside the deterministic bound.

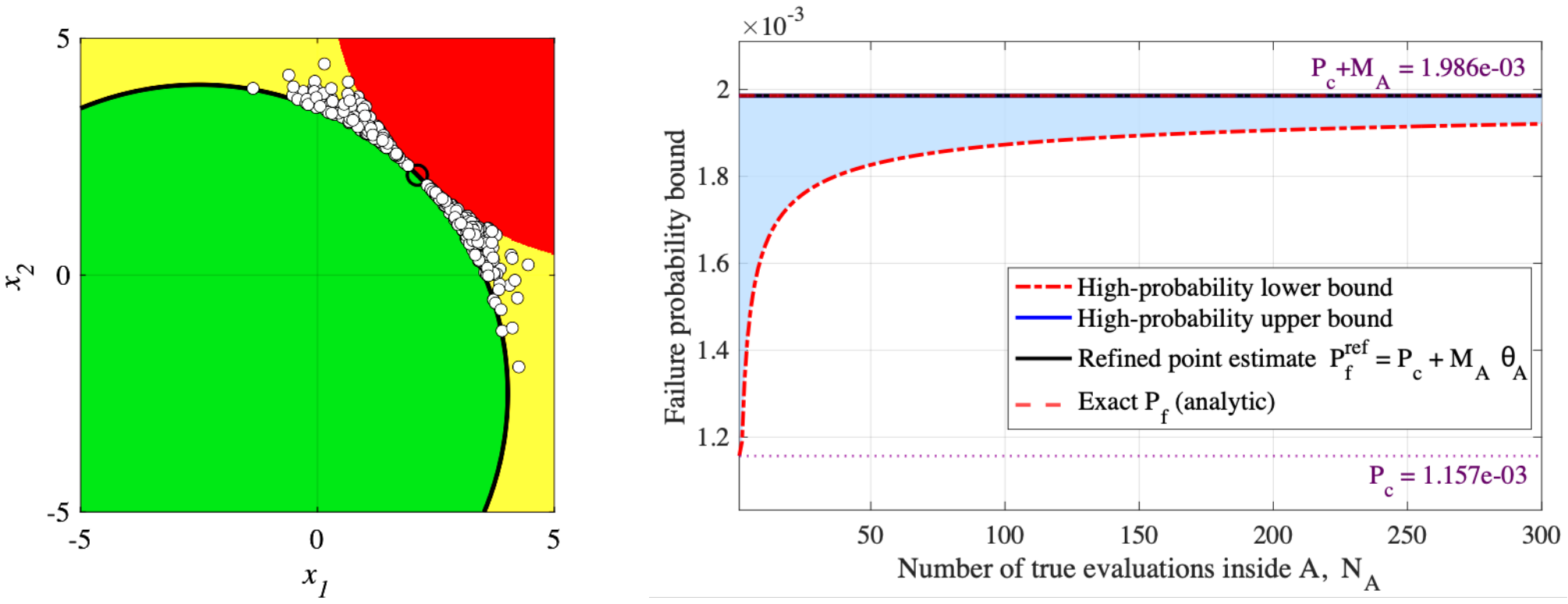

Figure 7. Refinement of the estimate for Example 2: left, sampling only in the ambiguity region of FORM; right, resulting high-probability bound.

### 5.4.3 Nonlinear cubic function

Consider the cubic performance function [68]

$$g^*(x) = 2 - x_2 - 0.1\, x_1^2 + 0.06\, x_1^3,$$

with the input vector $X \sim \mathcal{N}(0, I_2)$. The design point is obtained as $x^* = (0,2)$ (see Figure 8) with reliability index $\beta = 2$. The true failure probability, estimated by $3 \times 10^6$ Monte Carlo samples, is $P_f = 3.460 \times 10^{-2}$.

The gradient and Hessian are

$$\nabla g^*(x) = \begin{pmatrix} -0.2x_1 + 0.18x_1^2 \\ -1 \end{pmatrix},$$

$$\nabla^2 g^*(x) = \begin{pmatrix} -0.2 + 0.36x_1 & 0 \\ 0 & 0 \end{pmatrix}.$$

Over the compact domain $D_R = \{\| x \| \leq 5\}$, the Hessian operator norm is bounded by

$$L_2 = \sup_{\|x\| \leq 5} | -0.2 + 0.36x_1 | \leq 0.2 + 0.36 \cdot 5 = 2.0.$$

The third derivative $\partial^3 g^* / \partial x_1^3 = 0.36$ is constant, so $L_3 = 0.36$. The certificates for FORM and SORM are therefore

$$B_{\text{FORM}}(x) = \frac{L_2}{2} \| x - x^* \|^2 = \| x - x^* \|^2,$$

$$B_{\text{SORM}}(x) = \frac{L_3}{6} \| x - x^* \|^3 = 0.06 \, \| x - x^* \|^3.$$

Using Monte Carlo integration over the surrogate (the Taylor expansions) and the certificates, we obtain FORM certified interval: $[6.19 \times 10^{-3}, 9.59 \times 10^{-1}]$ with ambiguity mass $M_A = 0.953$. The large width indicates that the linear approximation is globally inadequate; the interval is valid but uninformative, serving as a warning.

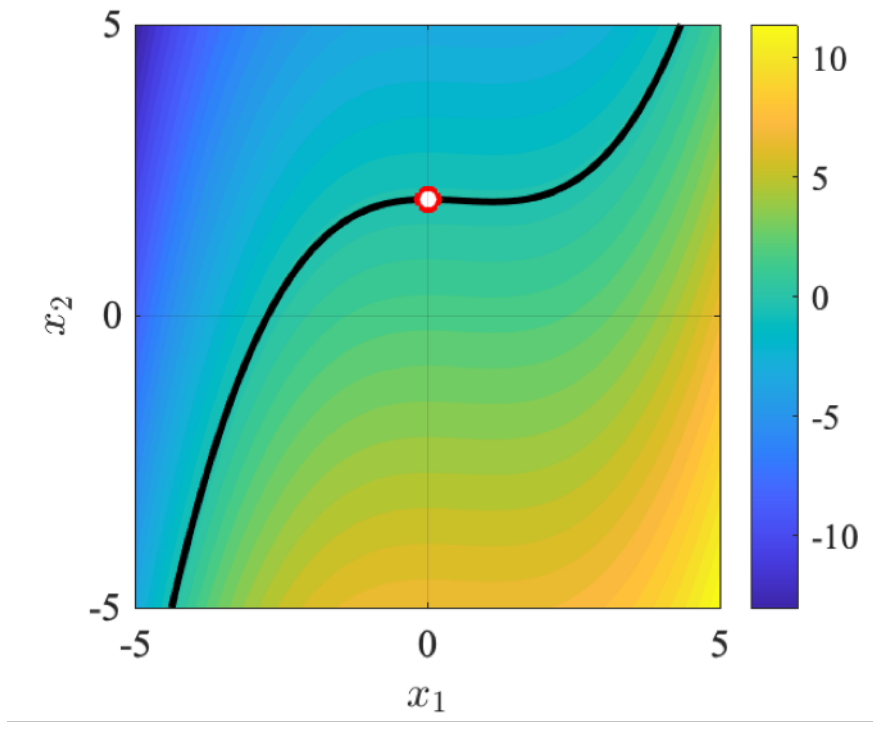

Figure 8. Performance function and design point for the cubic example (Example 2).

SORM certified interval is $[2.33 \times 10^{-2},\ 1.05 \times 10^{-1}]$ with $M_A = 0.0817$. This interval is substantially tighter and contains the true failure probability. The cubic certificate captures the nonlinearity well enough to yield a practically meaningful bound.

Classical point estimates (uncertified, assuming $B \equiv 0$) are $\hat{P}_f^{\mathrm{FORM}} = 2.275 \times 10^{-2}$ and $\hat{P}_f^{\mathrm{SORM}} = 2.937 \times 10^{-2}$; both underestimate the true value. The certified intervals, however, provide guaranteed bounds, and the ambiguity mass $M_A$ quantifies the residual epistemic uncertainty. The example confirms that the certified framework works for functions with moderate nonlinearity and that the SORM certificate, although not exact, can deliver a useful guaranteed interval when the third-derivative bound is known. When the ambiguity mass is large, the analysis honestly reports that the approximation is unreliable.

Asymptotic reliability theory assumes that for large $\beta$ the probability mass concentrates in a small neighbourhood of the design point, where the quadratic approximation is accurate. In this example, however, $\beta = 2$ is only moderate, and the true failure probability receives non-negligible contributions from regions where the cubic nonlinearity is significant. Consequently, the classical SORM point estimate underestimates $P_f$ by about 15%. The certified SORM interval does not depend on asymptotic arguments; and Figure 9 illustrates how the certificate $B(x)$ defines a band around the surrogate limit-state surface, whose width grows with distance from the design point (the red region indicates certain failure ($\tilde{g} \leq -B$), the yellow region indicates ambiguity ($| \tilde{g} | \leq B$), and the green region indicates certain safety ($\tilde{g} > B$)). It directly bounds the error using the third-derivative bound $L_3$ and guarantees that the true failure probability lies within $[2.33 \times 10^{-2}, 1.05 \times 10^{-1}]$. Moreover, the relatively small ambiguity mass shows that the certified interval is still informative, while the classical point estimate alone gives no indication of its own inaccuracy. This demonstrates that the certified framework remains valid and useful when asymptotic approximations are not yet accurate.

Figure 9 shows how the information content (captured by $L_3$) affects the certainty bounds in SORM relative to FORM (which yields smaller certain regions).

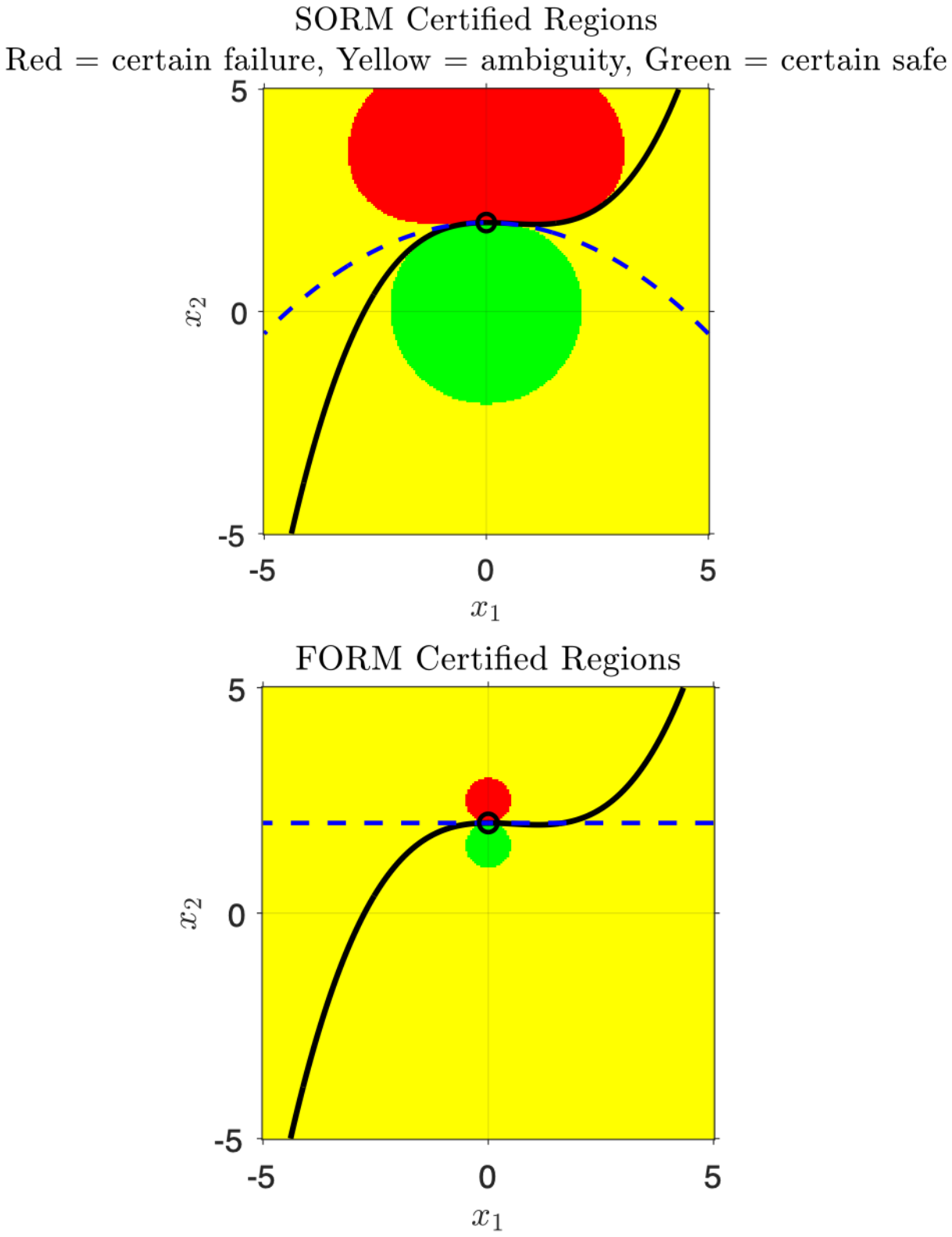

Figure 9. Certified reliability regions (certainly failed, ambiguous, certainly safe) for the FORM and SORM approximations of Cubic function.

Figure 10 shows targeted sampling of $g^*$ inside the SORM ambiguity region. Refining only the unresolved failure fraction $\hat{\theta}_A$, after $N_A = 300$ true evaluations it converges to $0.12$, yielding the refined point estimate $\hat{P}_f^{\text{ref}} = P_c + M_A\hat{\theta}_A = 3.3108 \times 10^{-2}$, within $3.7\%$ of the true $P_f = 3.4375 \times 10^{-2}$. The corresponding high-probability interval at $\delta = 0.05$ shrinks from its initial width to $[2.9583 \times 10^{-2}, 3.6734 \times 10^{-2}]$, and contains the true $P_f$.

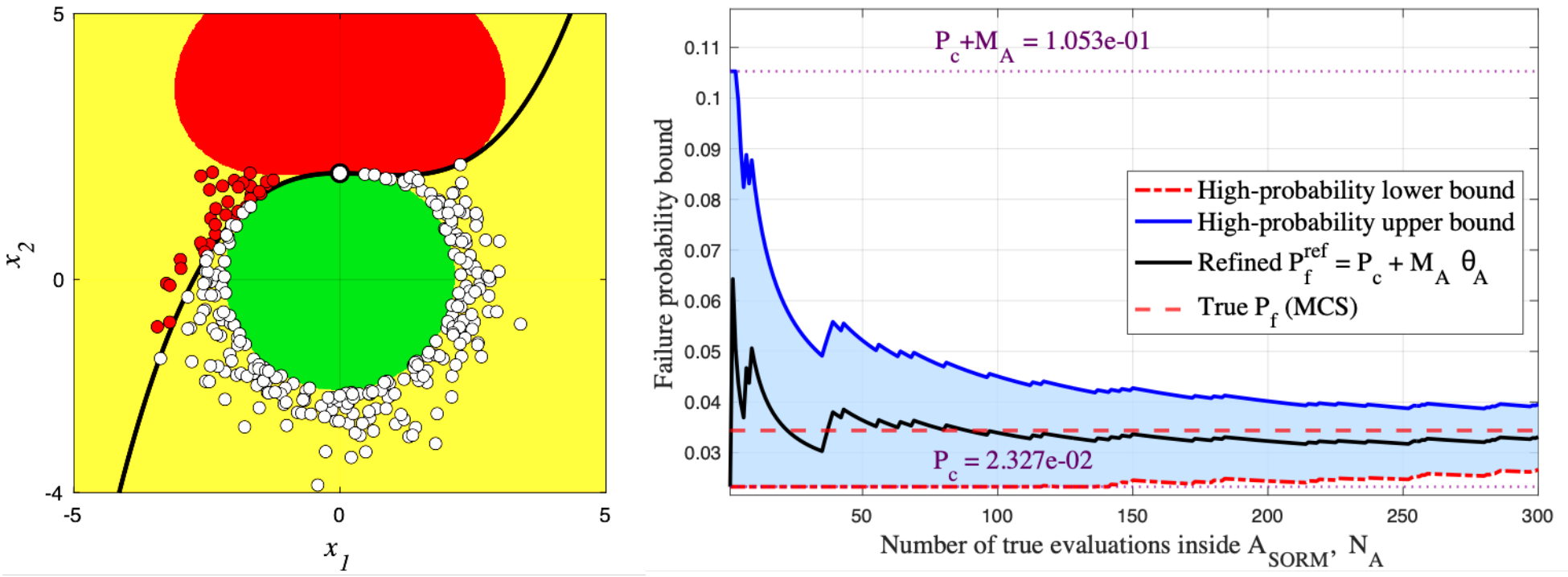

Figure 10. Refinement of the estimate for Example 3: left, sampling only in the ambiguity region of SORM; right, resulting high-probability bound.

**Remark 5.1.** Classical asymptotic reliability theory assumes that the failure domain is a single connected region with a unique design point that can be accurately identified by global optimisation (or can be extended to multiple failure regions when their design points are available). Under this assumption, asymptotic theory states that the failure probability $P_f$ can be approximated by $\Phi(-\beta)$ (FORM) or by a curvature-corrected expression (SORM), and that the error of these approximations vanishes as $\beta \rightarrow \infty$. However, Examples 2 and 3 show that the asymptotic error at finite $\beta$ can be non-negligible. In the quadratic example (Example 2), the quadratic Taylor expansion is exact, yet curvature-corrected SORM formula underestimates the exact probability of that same surrogate by about $2.6\%$ — an error introduced entirely by the asymptotic approximation, not by the surrogate. In the cubic example (Example 3), where $\beta = 2$ is only moderate and the failure mass receives non-negligible contributions from regions of significant cubic nonlinearity, the classical FORM and SORM estimates underestimate $P_f$ by about $34\%$ and $15\%$, respectively, while the certified intervals contain the true value.

The certified framework makes the assumptions of asymptotic theory explicit and turns them into a rigorous finite-sample statement. It complements asymptotic theory by offering a verifiable, non-asymptotic counterpart.

**Remark 5.2.** Rare events and high-dimensional inputs are among the principal challenges in reliability analysis. Once the certificate $(g, B)$ is fixed, estimating $P_c$ and $M_A$ costs $O\left(N^{-1/2}\right)$ per unit of accuracy, independent of dimension. This is a property of Monte Carlo estimation over the surrogate, and it distinguishes the framework from classical rare-event methods in which the sampling cost itself grows with $d$. The behavior of the certified interval under increasing dimension is governed by the certificate class, not by the framework itself. For the Taylor-based certificates of FORM and SORM, the dependence is explicit. The Gaussian tail term $\varepsilon_{\text{tail}} = \mathbb{P}(\| X \| > R)$ is bounded by $\exp\left(-\left(R - \sqrt{d}\right)^2/2\right)$ for $R > \sqrt{d}$, so $R$ must grow at least as $\sqrt{d}$ for a fixed tail tolerance.

For typical $x \in D_R$, $\| x - x^* \| \sim \sqrt{d}$, giving $B_{\text{FORM}} \sim d$ and $B_{\text{SORM}} \sim d^{3/2}$. The ambiguity mass therefore grows with dimension for a fixed certificate structure. This is the curse of dimensionality inherited by the FORM and SORM certificates (not by the framework) and it is the same limitation that affects FORM and SORM in their classical form. These approaches are used in Section 5 as illustrative examples because their certificates are derived in closed form from Taylor remainders, which makes the certified framework concrete and analytically transparent. They are not intended to represent the framework's general scaling behavior. Certificates that do not rely on a local polynomial bound over the entire domain scale differently.

Part II of this series develops a wide range of certified approaches, covering different classes of engineering problems and different types of available knowledge, each carrying its own certificate and each suited to the application it is designed for. The framework's contribution is not that it removes limitation of existing approaches, but that it makes the limitation of each certificate class explicit and auditable — so the practitioner can select the certified approach best suited to the problem at hand.

## 6. Conclusion

This study begins by establishing a reference point for interpreting conventional structural reliability results: what existing methods can claim and what their results do not establish.

Classic reliability methods provide failure-probability estimates and can quantify their statistical uncertainty for a stipulated computational model. However, without a justified bound relating that model to the true performance function, their estimates and confidence intervals do not necessarily bound the true failure probability of the physical system. The impossibility results make this limitation precise. For any method based on finitely many evaluations, if the admissible class is not restricted by a certificate or equivalent structural information, alternative performance functions can be constructed that agree with the available evaluations but have substantially different failure probabilities. For adaptive or randomized methods, these alternatives can produce indistinguishable evaluation transcripts with non-negligible probability. The method therefore cannot determine, from the available evidence alone, which failure probability corresponds to the true performance function. Consequently, a precise point estimate may be substantially different from the true failure probability, and a confidence interval quantifying only sampling uncertainty need not contain it.

The study then develops the mathematical foundations for overcoming this limitation. A pointwise error certificate restricts the admissible class and yields an exact, attainable interval for the true failure probability. The impossibility and minimax results characterize the limits of finite-evaluation estimation and what can be achieved once structural information is available. When a deterministic certificate cannot be established, probabilistic guarantees can also be obtained through coverage-based methods, including scenario optimisation and conformal prediction, or through direct stratified validation of the true performance function without requiring a coverage guarantee for the surrogate. Accordingly, the primary reliability result should be a guaranteed interval rather than an isolated point estimate. When a single value is required, the midpoint of the interval provides a minimax-optimal estimate under absolute error, while half the interval width quantifies its worst-case error over the admissible failure probabilities. Applications to FORM and SORM demonstrate how classical approximations can be supplemented with guaranteed reliability intervals that quantify their unresolved error.

Together, these results provide a foundation and a roadmap for extending classic reliability analysis: identify the available knowledge, translate it into justified structural or statistical guarantees, and use those guarantees to construct a reliability interval. Part II develops practical mechanisms for carrying out this extension.

The present framework assumes a fixed input probability distribution. Extensions to continuous-time first-passage reliability and distribution shift remain topics for future research.

## Appendix: Proofs

The appendix collects the proofs of the results stated in Sections 2–4.

### Proof of Theorem 2.1.

Because $X$ is atomless, the finite set $\{x_1, \ldots, x_n\}$ has probability zero. Without loss of generality, we assume the observed inputs $x_1, \ldots, x_n$ are distinct (coincident points can be merged, since $y_i = g^*(x_i)$ is single-valued). By inner regularity of $P_X$ on $\mathbb{R}^d$, choose a compact set $C$ with $P_X(X \in C) > 1 - \varepsilon/2$. Around each $x_i$, choose a small open ball $U_i$, pairwise disjoint, with $P_X(X \in U_i) < \varepsilon/(2n)$; let $K = C \setminus \bigcup_{i=1}^{n} U_i$, so $P_X(X \in K) > 1 - \varepsilon$ and $K$ contains no data point.

Since $K$ is compact and contains no $x_i$, choose $r > 0$ so that the closed balls $\bar{B}(x_i, r)$ are pairwise disjoint and disjoint from $K$. Let $\phi: \mathbb{R}^d \to [0, 1]$ be smooth with $\phi = 1$ on $K$ and $\phi = 0$ on every $\bar{B}(x_i, r)$. In particular $\phi(x_i) = 0$ for every $i$.

Let $g_0(x) = \sum_{i=1}^{n} y_i \, \psi(\| x - x_i \|)$, with $\psi$ continuous, $\psi(0) = 1$, $\psi(t) = 0$ for $t \geq \delta$, and $\delta$ smaller than the minimum pairwise distance among the $x_i$; then $g_0$ is continuous and $g_0(x_i) = y_i$.

Let $\bar{g_0}, \underline{g_0}$ be the maximum and minimum of $g_0$ on $K$, and set $M = \max(| \bar{g_0} |, | \underline{g_0} |) + 1$.

Define $g_1 = g_0 - M\phi$ and $g_2 = g_0 + M\phi$. Both interpolate the data (since $\phi(x_i) = 0$), and on $K$(where $\phi = 1$):

$$g_1(x) = g_0(x) - M \leq \bar{g_0} - M \leq -1 < 0,\ g_2(x) = g_0(x) + M \geq \underline{g_0} + M \geq 1 > 0.$$

Hence

$$P_X(g_1(X) \leq 0) \geq P_X(X \in K) > 1 - \varepsilon,\ P_X(g_2(X) \leq 0) \leq 1 - P_X(X \in K) < \varepsilon.$$

Since $\varepsilon > 0$ was arbitrary, the two functions $g_1, g_2$ — both consistent with the same finite data — produce failure probabilities differing by more than $1 - 2\varepsilon$. Any interval depending only on the data and containing both must have width greater than $1 - 2\varepsilon$; since $\varepsilon$ was arbitrary, its width must be at least one. Hence no interval depending only on the data and narrower than $[0,1]$ can be guaranteed to contain $P_f$.

**Proof of Theorem 3.1.** Part (a) establishes containment; part (b) establishes attainability.

**(a)** Let $h \in \mathcal{H}(g, B)$ be any admissible function. We show $P_X(h \leq 0) \in [P_c, P_c + M_A]$.

On $S^- = \{g < -B\}$, $h \leq g + B < 0$, so $S^- \subseteq \{h \leq 0\}$. On the boundary set $g = -B$, we also have $h \leq g + B = 0$. Combining, $\{g \leq -B\} \subseteq \{h \leq 0\}$, hence $P_X(h \leq 0) \geq P_X(g \leq -B) = P_c$.

On $S^+ = \{g > B\}$, $h \geq g - B > 0$, so $\{h \leq 0\} \cap S^+ = \emptyset$, hence $P_X(h \leq 0) \leq 1 - P_X(S^+) = P_X(g \leq B)$. Decompose $\{g \leq B\} = \{g < -B\} \cup \{-B \leq g \leq B\}$, so

$$P_X(g \leq B) = P_X(g < -B) + P_X(-B \leq g \leq B).$$

Meanwhile,

$$P_c + M_A = P_X(g \leq -B) + P_X(-B \leq g \leq B) = P_X(g < -B) + P_X(g = -B) + P_X(-B \leq g \leq B).$$

Subtracting the first identity from the second gives

$$P_X(g \leq B) = P_c + M_A - P_X(g = -B) \leq P_c + M_A,$$

since $P_X(g = -B) \geq 0$ always. Hence $P_X(h \leq 0) \leq P_c + M_A$, regardless of whether (R2) holds.

So every admissible $h$ satisfies $P_X(h \leq 0) \in [P_c, P_c + M_A]$.

**(b)** Fix $t \in [0,1]$. Since $X$ is atomless, so is the conditional law $P_X(\cdot \mid X \in A)$; there exists a measurable subset $E_t \subseteq A$ with $P_X(E_t) = t\, M_A$ ($E_0 = \emptyset$, $E_1 = A$). Define

$$h_t = \begin{cases} g - B, & x \in E_t, \\ g + B, & x \in \mathbb{R}^d \setminus E_t. \end{cases}$$

Modify $h_t$ at the finitely many ($P_X$-null) training points by setting $h_t(x_i) = g^*(x_i)$; this is valid since $g^*(x_i) \in [g(x_i) - B(x_i), g(x_i) + B(x_i)]$ by the certificate, and changes no probability. By construction, $| h_t(x) - g(x) | = B(x)$ off the training points, so $h_t \in \mathcal{H}(g, B)$.

Evaluating $P_X(h_t \leq 0)$ region by region:

- on $S^-$, $h_t = g + B < 0$, contributing $P_c$;
- on $S^+$, $h_t = g + B > 0$, contributing $0$;
- on $E_t \subseteq A$, $h_t = g - B \leq 0$ (since $| g | \leq B$ on $A$), contributing $P_X(E_t) = tM_A$;
- on $A \setminus E_t$, $h_t = g + B \geq 0$, with equality only possibly on $\{g = -B\} \cap (A \setminus E_t)$, which has $P_X$-measure zero under (R2), so this contributes $0$. Summing,

$$P_X(h_t \leq 0) = P_c + tM_A.$$

As $t$ ranges over $[0,1]$, this sweeps $[P_c, P_c + M_A]$.

**Proof of Corollary 3.1.**

We show $A = \{x: \exists\, h_1, h_2 \in \mathcal{H}(g, B) \text{ with } h_1(x) > 0 \text{ and } h_2(x) < 0\}$ up to a $P_X$-null set.

Take $h_+ = g + B$ and $h_- = g - B$, both in $\mathcal{H}(g, B)$. For $x \in A$, $| g(x) | \leq B(x)$, so $h_+(x) \geq 0$and $h_-(x) \leq 0$. Under (R2), $\{h_+ = 0\} = \{g = -B\}$ and $\{h_- = 0\} = \{g = B\}$ both have $P_X$- measure zero; hence for $P_X$-almost every $x \in A$, $h_+(x) > 0$ and $h_-(x) < 0$. Thus $A$ is contained in the right-hand side up to a $P_X$-null set.

Conversely, if $x \notin A$ then $| g(x) | > B(x)$. If $g(x) > B(x)$, every $h \in \mathcal{H}(g, B)$ satisfies $h(x) \geq g(x) - B(x) > 0$, so no $h$ with $h(x) < 0$ exists; symmetrically, if $g(x) < -B(x)$, every $h$satisfies $h(x) \leq g(x) + B(x) < 0$, so no $h$ with $h(x) > 0$ exists. Either way $x$ is not in the right-hand side. Hence the right-hand side is contained in $A$, and the two sets coincide up to a $P_X$-null set.

Finally, let $R$ be measurable and suppose the sign is fixed by the certificate over all $h \in \mathcal{H}(g, B)$ on $R^c$. Then $R^c$ contains no point of the right-hand side, since at such a point two admissible functions would take opposite signs. Hence the right-hand side is contained in $R$, and since $A$ coincides with it up to a null set, $P_X(A \setminus R) = 0$.

## Proof of Corollary 3.2.

Partition the failure event: $P_f = P_X(g^* \leq 0, S^-) + P_X(g^* \leq 0, A)$ (the $S^+$ term vanishes, since $g > B$ there forces $g^* \geq g - B > 0$).

On $S^-$, the certificate forces $g^* \leq g + B < 0$, so $\{g^* \leq 0\} \supseteq S^-$, giving $P_X(g^* \leq 0, S^-) = P_X(S^-)$. Since $\{g \leq -B\} = S^- \cup \{g = -B\}$ and, under (**R2**), $P_X(g = -B) = 0$, we get $P_X(S^-) = P_X(g \leq -B) = P_c$. Hence $P_X(g^* \leq 0, S^-) = P_c$.

On $A$, $P_X(g^* \leq 0,\ X \in A) = P_X(A)\, P_X(g^* \leq 0 \mid X \in A) = M_A \theta_A$

Summing, $P_f = P_c + M_A \theta_A$. When $M_A = 0$, both sides equal $P_c$ and the decomposition holds for any $\theta_A \in [0, 1]$.

## Proof of the MSE Bound

Let $p_0 = P_c$ and $p_1 = P_c + M_A$, attained by $h_0 := h_{t=0}$ and $h_1 := h_{t=1}$ from B.2. Any estimator $\hat{P}_f$ depending only on $(g, B, D_n)$ cannot distinguish $g^* = h_0$ from $g^* = h_1$: its input distribution is invariant under the choice $g^* = h_0$ vs. $g^* = h_1$, since the estimator's arguments are identical under both. Place equal probability $1/2$ on each. The average MSE is

$$\frac{1}{2} E_{h_0} \left[ \left( \hat{P}_f - p_0 \right)^2 \right] + \frac{1}{2} E_{h_1} \left[ \left( \hat{P}_f - p_1 \right)^2 \right] = \frac{1}{2} E_{rand} [a^2 + b^2],$$

where $a := \hat{P}_f - p_0$, $b := p_1 - \hat{P}_f$. Since $a + b = p_1 - p_0 = M_A$ is fixed, $a^2 + b^2 \geq (a + b)^2 / 2 = M_A^2 / 2$ pointwise, so the average is at least $M_A^2 / 4$. The supremum over $\mathcal{H}(g, B)$ dominates this two-point average, so

$$\sup_{h \in \mathcal{H}(g, B)} E_h \left[ \left( \hat{P}_f - P_X(h(X) \leq 0) \right)^2 \right] \geq \frac{M_A^2}{4}.$$

The midpoint $\hat{P}_f^{mid} = P_c + M_A / 2$ gives $a = b = M_A / 2$ exactly, attaining the bound.

## Proof of Theorem 3.3

Let $E_n = \{ | g_n(X) | \leq B_n(X) \}$. On $E_n$, the triangle inequality gives $| g^*(X) | \leq | g_n(X) - g^*(X) | + | g_n(X) | \leq 2B_n(X)$, so $\mathbf{1}_{E_n}(X) \leq \mathbf{1}_{\{|g^*(X)| \leq 2B_n(X)\}}$.

Since $B_n(X) \to 0$ for $P_X$-almost every $X$ and $P_X(g^*(X) = 0) = 0$, for $P_X$-almost every $X$ we eventually have $2B_n(X) < | g^*(X) |$, so the right-hand indicator tends to $0$ almost surely. By dominated convergence, $M_{A,n} = P_X(E_n) \to 0$.

By the containment direction of Theorem 3.1 (Appendix B.1), applied to $(g_n, B_n)$, every admissible function satisfies $P_X(h(X) \leq 0) \in [P_{c,n}, P_{c,n} + M_{A,n}]$. Since $g^* \in \mathcal{H}(g_n, B_n)$, we obtain $P_{c,n} \leq P_f \leq P_{c,n} + M_{A,n}$.

Therefore $0 \leq P_f - P_{c,n} \leq M_{A,n} \to 0$, giving $P_{c,n} \to P_f$; and $0 \leq (P_{c,n} + M_{A,n}) - P_f \leq M_{A,n} \to 0$, so the upper endpoint converges to $P_f$ as well. Hence the certified interval collapses to $\{P_f\}$.

**Proof of Theorem 4.1.**

(a) Let $\nu = \min(Q_a, Q_b)$; it has mass $\omega_n$ and $\nu \leq Q_s$. Since $\nu \leq Q_a$, $\nu(\theta_a \notin I_n) \leq \delta_a$, and likewise for $b$. Hence $\nu(\theta_a \in I_n, \theta_b \in I_n) \geq \omega_n - \delta_a - \delta_b$, and on that event $I_n$ contains two points a distance $\Delta$ apart. Since $\nu \leq Q_s$, (4.3) follows.

(b) Under the stated assumption, the two experiment laws coincide on the event that no $X_i$ falls in $R$, which has probability $(1 - p)^n$. They are mutually singular on its complement, because $g_a > 0$ $P_X$-almost everywhere on $R$, whereas $g_b \leq 0$ throughout $R$, so a query in $R$ (outside a $P_X$-null set) returns values of opposite sign under the two functions. Thus $\omega_n = (1 - p)^n$. Since $g_b \leq 0$ on $R$, $\theta(g_b) \geq P_X(R) = p$; off $R$, $g_b = g_a > 0$ $P_X$-almost surely, so $\theta(g_b) = p$ exactly and $\Delta = p$. Part (a) gives (4.4), and the resolution requirement gives $(1 - p)^n - 2\delta \leq \gamma$, which is (4.5). The last inequality in (4.5) uses $\ln\{1/(1 - p)\} \leq p/(1 - p)$.

(c) Couple the experiments using the same realisation of the auxiliary information and internal randomisation (a common seed), with the same query rules given the observed history. Under $g_0$ the first query is a function of the seed alone and each later query is a function of the seed and the responses so far; under $g_j^{\pm}$ the same rule applies with $g_j^{\pm}$ in place of $g_0$. Write $g_j$ for $g_j^+$ or $g_j^-$, and let $E_j$ be the event (on the seed) that no query of the $g_0$-run falls in the $j$-th cell. On $E_j$ the two runs receive identical responses at every query, because $g_j = g_0$ off the cell; by induction the query sequences agree, so both runs return the same data and the same interval $I_n$. In the exact case $| \theta(g_j) - p_0 | = \tau$, so on $E_j$ the event $\{\theta(g_0) \in I_n\} \cap \{\theta(g_j) \in I_n\}$ forces $\operatorname{diam} I_n \geq \tau$. The failure of that event has probability at most $2\delta_0$ on $E_j$: $\Pr\{\theta(g_0) \notin I_n\} \leq \delta_0$ by validity under $g_0$, and, since the two runs coincide on $E_j$, $\Pr(E_j \cap \{\theta(g_j) \notin I_n\}) \leq Q_{g_j}\{\theta(g_j) \notin I_n\} \leq \delta_0$ by validity under $g_j$. Hence $Q_{g_0}\{\operatorname{diam} I_n \geq \tau\} \geq \Pr(E_j) - 2\delta_0$. Each query lies in at most one cell, so $\sum_j \Pr(E_j^c) \leq n$, and the average of $\Pr(E_j)$ over the $K$ alternatives is at least $1 - n/K$. This gives (4.6), and (4.7) follows from the resolution requirement. The counting step is related to the multiple-hypothesis lower-bound methods of [65]. For the upper limit, on $E_j$ the two limits coincide, so $E_j \cap \{\bar{\theta}_n < p_0 + \tau\}$ implies $\bar{\theta}_n < \theta(g_j^+)$, an event of probability at most $\delta_0$ under $g_j^+$. With $Q_{g_0}\{\bar{\theta}_n \geq p_0 + \tau\} \leq \gamma$ this gives $\Pr(E_j) \leq \delta_0 + \gamma$, and averaging over the $K_+$ cells proves the claim. The lower limit is symmetric. For the continuous perturbations the same argument gives the corresponding bounds with threshold $\tau - \iota$.

(d) Since $| t - \theta_a | + | t - \theta_b | \geq \Delta$ for every $t$, integrating against $\nu \leq Q_s$ gives $E_{Q_a} | T - \theta_a | + E_{Q_b} | T - \theta_b | \geq \Delta \, \omega_n$. The maximum is at least half the sum.

**Proof of Theorem 4.2.**

Throughout, all probabilities $P_X(\cdot)$ are conditional on the realized dataset $D$, and all sets below are measurable by assumption. The interval predictor satisfies $L_D(x) \leq U_D(x)$ for all $x \in \mathcal{X}$, so the sets $S_D^-, A_D, S_D^+$ defined below are disjoint and cover $\mathcal{X}$.

For a realized dataset $D$, define the coverage event

$$C_D = \{x \in \mathcal{X}: g^*(x) \in [L_D(x), U_D(x)]\}.$$

By definition, $P_X(C_D^c) = \eta(D)$. Recall the partition

$$S_D^- = \{x: U_D(x) \leq 0\},\ A_D = \{x: L_D(x) \leq 0 < U_D(x)\},\ S_D^+ = \{x: L_D(x) > 0\},$$

and write $P_c(D) = P_X(S_D^-)$, $M_A(D) = P_X(A_D)$. Since $L_D \leq U_D$, the sets $S_D^-$ and $A_D$ are disjoint and

$$\{x: L_D(x) \leq 0\} = S_D^- \cup A_D, \text{ hence } P_X(\{L_D \leq 0\}) = P_c(D) + M_A(D). \qquad (*)$$

If $x \in S_D^- \cap C_D$, then $g^*(x) \leq U_D(x) \leq 0$, so $S_D^- \cap C_D \subseteq \{x: g^*(x) \leq 0\}$. Consequently,

$$\begin{aligned} P_f &\geq P_X(S_D^- \cap C_D) \\ &= P_c(D) - P_X(S_D^- \cap C_D^c) \\ &\geq P_c(D) - P_X(C_D^c) \\ &= P_c(D) - \eta(D), \end{aligned}$$

where the penultimate step uses $S_D^- \cap C_D^c \subseteq C_D^c$.

If $g^*(x) \leq 0$ and $x \in C_D$, then $L_D(x) \leq g^*(x) \leq 0$, so $\{x: g^*(x) \leq 0\} \cap C_D \subseteq \{x: L_D(x) \leq 0\}$. Using $(*)$,

$$\begin{aligned} P_f &= P_X(\{g^* \leq 0\} \cap C_D) + P_X(\{g^* \leq 0\} \cap C_D^c) \\ &\leq P_X(\{L_D \leq 0\}) + P_X(C_D^c) \\ &= P_c(D) + M_A(D) + \eta(D). \end{aligned}$$

Combining the two inequalities gives, for every realized $D$,

$$P_c(D) - \eta(D) \ \leq \ P_f \ \leq \ P_c(D) + M_A(D) + \eta(D).$$

On the event $\{\eta(D) \leq \epsilon\}$, this implies

$$\max\{0,\ P_c(D) - \epsilon\} \ \leq \ P_f \ \leq \ \min\{1,\ P_c(D) + M_A(D) + \epsilon\},$$

where the clipping is legitimate because $P_f \in [0, 1]$ always. By the assumed coverage condition,

$$P_D\{\eta(D) \leq \epsilon\} \geq 1 - \delta.$$

Therefore the stated reliability bracket contains $P_f$ with probability at least $1 - \delta$ over the randomness of $D$.

**Proof of Corollary 4.1.**

The pathwise inequalities $P_c - \eta \leq P_f \leq P_u + \eta$ hold for every $D$, and $P_f$ is constant; take expectations.

**Proof of Corollary 4.2.**

On $\{\eta \leq \epsilon\}$, Theorem 4.2 gives $P_f \geq P_c(D) - \epsilon$ and $P_f \leq P_u(D) + \epsilon$. Conditional on $D$, the limits satisfy $P_c(D) \geq \ell_{CP}$ and $P_u(D) \leq u_{CP}$ simultaneously with probability at least $1 - \delta_{MC}$ by the union bound.

**Proof of Theorem 4.3.**

The four events

$$r_- \leq u_-, \qquad \ell_A \leq r_A, \qquad r_A \leq u_A, \qquad r_+ \leq u_+$$

hold simultaneously with probability at least $1 - 4\alpha_v = 1 - \delta_v$, by the union bound. Substitution into $P_f = w_-(1 - r_-) + w_A r_A + w_+ r_+$ gives (4.20).